\documentclass[a4paper,11pt]{article}
\usepackage{jheppub}
\usepackage[utf8]{inputenc}
\usepackage[T1]{fontenc}
\usepackage{amsfonts,bm,mathtools}

\numberwithin{equation}{section}

\newcommand{\xP}{x_{\mathbb{P}}}
\newcommand{\YP}{Y_{\mathbb{P}}}
\newcommand{\xop}{x_{\mathrm{op}}}
\newcommand{\xBj}{x_{\mathrm{Bj}}}
\newcommand{\bK}{\bm{K}}
\newcommand{\bD}{\bm{\Delta}}
\newcommand{\bP}{\bm{P}}
\newcommand{\bq}{\bm{q}}
\newcommand{\bp}{\bm{p}}
\newcommand{\bR}{\bm{R}}
\newcommand{\bb}{\bm{b}}
\newcommand{\bx}{\bm{x}}
\newcommand{\bz}{\bm{z}}
\newcommand{\br}{\bm{r}}

\newcommand{\bs}{\bm{s}}
\newcommand{\bk}{\bm{k}}
\newcommand{\Tr}{\mathrm{Tr}}
\newcommand{\dd}{\mathrm{d}}

\title{Gauge equivalence and azimuthal structure of diffractive TMDs at small $x$}

\author[a]{Lei Wang}

\affiliation[a]{Key Laboratory of Quark and Lepton Physics (MOE)\\
and Institute of Particle Physics, Central China Normal University,\\
No.\ 152 Luoyu Road, Wuhan, Hubei 430079, China}

\emailAdd{leiwang@ccnu.edu.cn}

\abstract{Within the Colour Glass Condensate effective theory at tree level, small Pomeron momentum fraction, single-spectator accuracy, and coherent colour-singlet projection, we study the polarization and azimuthal structure of quark and gluon diffractive transverse-momentum-dependent parton distributions (DTMDs) at finite recoil, and prove the analytic equivalence between their target-gauge operatorial and projectile-gauge colour-dipole formulations. Starting from established Collins--Soper operator definitions and adapting linearized Yang--Mills thin-shockwave matching to target light-cone gauge, we derive the massive quark and open-index gluon DTMDs at arbitrary recoil and show that the gluon shockwave contact term vanishes under coherent colour-singlet averaging. In the forward limit, building on earlier matching reports, a trace--traceless decomposition and two model-independent triple-Bessel identities establish pointwise equivalence with the dipole picture. From the full finite-recoil kernels, we derive two new structural results under distinct conditions. The symmetric traceless (linearly polarized) gluon DTMD tensor vanishes identically before momentum integration for arbitrary recoil, arbitrary dipole angular correlations, and every target helicity transition. Separately, for a radial dipole amplitude of a spin-zero target or spin-independent diagonal transition, transforming to dipole-midpoint momentum and a boost-invariant splitting variable with the corresponding Jacobian removes all kernel recoil dependence. Every non-zero azimuthal harmonic then vanishes, while the leading kinematic second harmonic in conventional bins follows from the forward differential spectrum. Numerical studies in saturation and finite-target dipole models illustrate these results.}


\begin{document}
\maketitle
\flushbottom

\section{Introduction}
\label{sec:intro}

A central goal of high-energy nuclear and particle physics is to map the multi-dimensional partonic structure of nucleons and heavy nuclei at small Bjorken-$x$. In this regime, nonlinear gluon interactions generate gluon saturation and a semi-hard saturation scale $Q_s$~\cite{Gelis:2010nm,Kovchegov:2012mbw}. Coherent diffractive processes in deep inelastic scattering (DIS) at the future Electron-Ion Collider (EIC)~\cite{Accardi:2012qut,AbdulKhalek:2022hcn} and in ultraperipheral heavy-ion collisions (UPCs) at the LHC~\cite{Klein:2019qfb,CMS:2022lbi,ATLAS:2024mvt} are well suited to probe this regime. Because coherent diffraction proceeds via elastic, colour-singlet scattering off the nuclear target, the cross section is quadratic in the dipole scattering amplitude~\cite{Wusthoff:1997fz,Hebecker:1997gp,Buchmuller:1998jv,Golec-Biernat:1999qor,Hautmann:1998xn,Hautmann:1999ui,Golec-Biernat:2001gyl}. In the correlation limit, the $K_\perp$-integrated cross section for massless partons (or when a heavy-quark mass enters only the hard factor rather than the diffractive splitting scale) is therefore controlled by strong scattering in the black-disk regime even in the presence of hard scales such as the photon virtuality $Q^2$ or a large dijet relative transverse momentum $P_\perp$~\cite{Iancu:2021rup,Iancu:2022lcw,Iancu:2023lel}. For the differential spectrum, the transition scale is more specific: in forward massless kinematics it occurs parametrically at the effective saturation scale $\widetilde{Q}_s(x) = \sqrt{1-x}\,Q_s$, where $x$ is the active parton's fraction of the diffractive exchange~\cite{Iancu:2022lcw,Hauksson:2024bvv}. For $K_\perp \gg \widetilde{Q}_s(x)$, small dipoles in the weak-scattering regime dominate even when $K_\perp < Q_s$, and a heavy-quark mass entering the quark DTMD splitting scale likewise selects small dipoles when $m \gg \widetilde{Q}_s(x)$~\cite{Caucal:2026}.

Over the past decade, the connection between the Colour Glass Condensate (CGC) effective theory and transverse-momentum-dependent (TMD) factorization at small $x$ has been extensively developed for inclusive hard processes~\cite{Marquet:2009ca,Dominguez:2010xd,Dominguez:2011wm,Metz:2011wb,Dominguez:2011br,Xiao:2017yya,Boussarie:2023izj} and more recently extended to hard diffractive production~\cite{Boussarie:2014lxa,Boussarie:2016ogo,Iancu:2021rup,Hatta:2022lzj,Beuf:2022kyp,Iancu:2022lcw,Fucilla:2022wcg,Iancu:2023lel,Beuf:2024msh,Hauksson:2024bvv,Bhattacharya:2025,Caucal:2026}. Diffractive TMD (DTMD) factorization has been formulated along two complementary lines. In the projectile colour dipole picture using light-cone perturbation theory (LCPT) in $A^+ = 0$ gauge, it was shown that diffractive semi-inclusive DIS (SIDIS) and diffractive $(2+1)$-jet production in the correlation limit factorize into a hard factor and universal quark and gluon DTMDs of the Pomeron, first for massless partons~\cite{Iancu:2022lcw,Hauksson:2024bvv} and recently including heavy-quark mass corrections~\cite{Caucal:2026}. In that picture, the soft third parton emitted in the projectile wavefunction is reinterpreted as a partonic constituent of the Pomeron. Independently, generalizing the gauge-invariant Collins--Soper and fracture-function operator definitions of diffractive parton distributions~\cite{Collins:1981uw,Collins:1997sr,Trentadue:1993ka,Berera:1995fj}, Ref.~\cite{Hatta:2022lzj} evaluated the quark and gluon DTMDs directly from target-side operator matrix elements in momentum space, while Ref.~\cite{Bhattacharya:2025} recently obtained coordinate-space expressions from these operator definitions with full finite momentum transfer.

Although the projectile dipole picture and the target operatorial formalism describe the same physical observables at small $x$, their analytic equivalence is not immediately transparent. In Footnote~3 of Ref.~\cite{Iancu:2022lcw}, it was noted that the agreement between the gluon-dipole LCPT expression and the momentum-space operatorial result of Ref.~\cite{Hatta:2022lzj} had been checked only numerically at that time. More recently, Refs.~\cite{Bhattacharya:2025,Caucal:2026} reported forward matching between the coordinate- and momentum-space representations while extending the formalism to heavy-quark masses and finite transverse momentum transfer $\bD_\perp \neq 0$, though a step-by-step pointwise proof connecting the trace-containing momentum kernel of Ref.~\cite{Hatta:2022lzj} to its azimuthally integrated radial forms (Eqs.~(C1)--(C2)) remained useful to establish explicitly. Beyond the forward limit, diffractive azimuthal correlations have attracted strong interest as probes of small-$x$ gluon Wigner distributions and elliptic gluon tomography~\cite{Hatta:2016dxp,Hatta:2024xy,Shao:2024nor}. In particular, Ref.~\cite{Caucal:2026} derived the heavy-quark DTMD and finite-recoil momentum-space splitting kernels in Eqs.~(4.54), (C.17)--(C.19), and~(D.7). It emphasized that $\bD_\perp$ enters both the dipole correlator and the splitting kernels (whereas Ref.~\cite{Hatta:2022lzj} kept $\bD_\perp$ only in the dipole correlator), and asked whether the open-index gluon DTMD tensor $G^{nr}(\bK, \bD)$ acquires non-trivial tensor structures beyond $\delta^{nr}$ at $\bD_\perp \neq 0$. Meanwhile, Ref.~\cite{Hatta:2024xy} studied elliptic dipole correlations and showed that the linearly polarized gluon DTMD vanishes when evaluated with the forward splitting kernel of Ref.~\cite{Hatta:2022lzj} (Sec.~V, Eqs.~(38)--(41)), in contrast to inclusive small-$x$ Weizs\"acker--Williams and dipole gluon TMDs where linear polarization is sizable~\cite{Metz:2011wb,Dominguez:2011br}.

These developments lead to two concrete physical questions beyond forward gauge equivalence. One is whether a linearly polarized (symmetric traceless) gluon DTMD survives once the full finite-recoil $\bD_\perp \neq 0$ splitting kernel and arbitrary intrinsic angular correlations in the target dipole are retained, or whether it remains identically zero. The other concerns the large purely kinematic $\cos(2\phi)$ azimuthal modulations ($v_2 \sim 0.1\text{--}0.6$) generated by exact spectator recoil even for a completely isotropic target, and whether one can analytically separate this kinematic recoil background from intrinsic angular correlations in the dipole amplitude $T(\bR, \bb)$, such as an elliptic term proportional to $\cos(2\psi)$.

In this paper, we work throughout within the established tree-level, small-$\xP$, single-spectator ($s^+ > 0$), coherent colour-singlet CGC setting of Refs.~\cite{Iancu:2022lcw,Hatta:2022lzj,Hauksson:2024bvv,Bhattacharya:2025,Caucal:2026}, and contribute both an explicit target-gauge derivation with pointwise analytic equivalence and two new finite-recoil structural results. Starting from the operator definitions of Refs.~\cite{Collins:1997sr,Hatta:2022lzj} in the pure-gauge target light-cone gauge $A^- = 0$ (where the future-pointing Wilson lines reduce to unity), we perform a direct field-insertion derivation of the massive quark and open-index gluon DTMDs at arbitrary $\bD_\perp$. For the gluon channel, adapting the linearized Yang--Mills thin-shockwave boundary matching of Ref.~\cite{Epelbaum:2013waa} traces the colour-singlet cancellation of single Wilson-line derivative structures (discussed in a different formalism in Eqs.~(6.23)--(6.25) of Ref.~\cite{Bhattacharya:2025}) directly to the transverse field jump at $x^+ = 0$, separating the shockwave contact term from the distributional contact term of the spin-2 Fourier transform. This target-gauge derivation reproduces the finite-recoil expressions of Refs.~\cite{Caucal:2026,Bhattacharya:2025}. In the forward limit, an exact trace--traceless decomposition of the four-term subtracted gluon kernel together with two model-independent pointwise triple-Bessel identities explicitly connects Ref.~\cite{Hatta:2022lzj} (including its radial Eqs.~(C1)--(C2)) to Refs.~\cite{Iancu:2022lcw,Hauksson:2024bvv}, completing the analytic correspondence raised in Footnote~3 of Ref.~\cite{Iancu:2022lcw}.

Building on the complete finite-recoil kernels, we then establish two new properties of coherent DTMDs at $\bD_\perp \neq 0$. By a direct $2\times 2$ matrix identity, we prove that the symmetric traceless (linearly polarized) projection of the open-index gluon DTMD tensor vanishes identically before momentum integration, for arbitrary $\bD_\perp \neq 0$, arbitrary intrinsic dipole angular correlations, and every target helicity transition. When contracted with a symmetric unpolarized hard tensor $H_{nr}$, the gluon DTMD therefore contributes only through its scalar trace ($H_{nr}G^{nr} = \frac{1}{2}H_{ii}F_g$), so any tree-level $\cos(2\phi)$ modulation residing in the gluon DTMD itself comes solely from $F_g$ rather than from linear gluon polarization (while the hard factor trace $H_{ii}$ and phase-space weights may still carry azimuthal dependence in a physical cross section). Under the separate assumption of a radial dipole amplitude $T(\bR,\bb) = T(R^2, b^2)$ (for a spin-zero target or spin-independent diagonal transition amplitude), we also show that transforming from fixed $(\bK, x)$ to the dipole-midpoint transverse momentum $\bP = \bK - \bD/2$ and the boost-invariant scale variable $u = \frac{x}{1-x}[(\bK-\bD)^2 + m^2]$, together with the Jacobian-weighted density $\widehat{F}_i = (1-x)F_i$, removes all explicit recoil dependence from the splitting kernels. Every non-zero azimuthal harmonic $\widehat{v}_n$ ($n \ge 1$) then vanishes identically to all orders in $\Delta_\perp$, without requiring radial factorization between $R$ and $b$. This gives a model-independent null test for the radial dipole approximation, and also yields a small-recoil expansion predicting the kinematic $v_2$ in fixed-$(K,x)$ bins directly from the forward differential spectrum.

This paper is organized as follows. In Section~\ref{sec:operator}, we review the kinematics and pure-gauge shockwave background in $A^- = 0$ gauge and derive the massive quark and open-index gluon DTMDs at finite momentum transfer, including the linearized Yang--Mills thin-shockwave matching. In Section~\ref{sec:equivalence}, we prove the analytic equivalence between the target-gauge operatorial expressions and the projectile-gauge dipole LCPT formulas, establishing the trace--traceless reduction of the gluon kernel of Ref.~\cite{Hatta:2022lzj}, the distributional spin-2 Fourier transform, and the two pointwise triple-Bessel identities. Section~\ref{sec:massive_recoil} summarizes the heavy-quark mass dependence and aligns our finite-recoil coordinate-space representations with Refs.~\cite{Caucal:2026} and~\cite{Bhattacharya:2025}. In Section~\ref{sec:azimuthal}, we prove the vanishing of the linearly polarized gluon DTMD at finite recoil, construct the $(\bP, u)$ kinematic-cancellation transformation and small-recoil expansion, and specify their domain of validity, including the role of higher-harmonic interference. Section~\ref{sec:numerics} illustrates these analytic results numerically in the GBW, MV, and idealized finite-target dipole models. Finally, Section~\ref{sec:conclusions} summarizes our findings and outlines perspectives for future work. The unit-circle contour derivation of the triple-Bessel identities and details of the numerical consistency checks are collected in Appendices~\ref{app:contour} and~\ref{app:benchmarks}. Throughout the paper, equation numbers cited from prior works refer to the arXiv versions listed in the bibliography.

\section{Operator definitions and target-gauge (\texorpdfstring{$A^- = 0$}{A-=0}) calculation}
\label{sec:operator}

In this section, we evaluate the gauge-invariant quark and gluon DTMD operator matrix elements of Refs.~\cite{Collins:1997sr,Hatta:2022lzj} directly in the target light-cone gauge $A^- = 0$. In this gauge, the future-pointing gauge links entering the operator definitions reduce to the identity matrix, while the interaction with the nuclear shockwave is carried by a time-independent pure-gauge transverse potential in the past light-cone region $x^+ < 0$.

\subsection{Kinematics, pure-gauge shockwave, and shift lemma}

We follow the light-cone conventions of Refs.~\cite{Iancu:2022lcw,Hauksson:2024bvv,Caucal:2026}. For any four-vector $v^\mu$, the light-cone components are $v^\pm = (v^0 \pm v^3)/\sqrt{2}$, the scalar product is $v\cdot w = v^+ w^- + v^- w^+ - \bm{v}\cdot\bm{w}$, the partial derivatives are $\partial_+ = \partial/\partial x^+ = \partial^-$, $\partial_- = \partial/\partial x^- = \partial^+$, and $\partial_i = \partial/\partial x^i = -\partial^i$, and the covariant derivative is $D_\mu = \partial_\mu + i g A_\mu$. Note that Refs.~\cite{Hatta:2022lzj,Bhattacharya:2025} use a right-moving target with large $P^+$, which is related to our left-moving target convention by exchanging the $+$ and $-$ indices.

Neglecting the nucleon mass, the incoming left-moving nucleon has momentum $P_N^\mu = (0, P_N^-, \bm{0})$ and scatters elastically into a final-state nucleon with momentum $P_N'^\mu = (\Delta_\perp^2/[2(1-\xP)P_N^-], (1-\xP)P_N^-, -\bD)$. The Pomeron carries four-momentum $\Delta^\mu = P_N^\mu - P_N'^\mu = (\Delta^+, \xP P_N^-, \bD)$, with $\Delta^+ \simeq 0$ at $P_N^- \to \infty$ and Mandelstam invariant $t = -\Delta_\perp^2/(1-\xP)$. Since Ref.~\cite{Hatta:2022lzj} defines $P_N' = P_N + \Delta_{\mathrm{op}}$, our recoil vector satisfies $\bD = -\bD_{\mathrm{op}}$. The active ($t$-channel) parton carries transverse momentum $\bK$ and longitudinal momentum fraction $\xop \equiv k^-/P_N^- = x\xP$, which coincides with $\xBj$ in leading-twist quark SIDIS though not in general dijet kinematics such as Eq.~(4.25) of Ref.~\cite{Iancu:2022lcw}. Its four-momentum is $k^\mu = (k^+, x\xP P_N^-, \bK)$. At tree level and single-spectator accuracy, the unobserved on-shell ($s$-channel) spectator parton $X$ of mass $m$ ($m=0$ for gluons and $m \ge 0$ for quarks) carries
\begin{equation}
  k_s^\mu = \Delta^\mu - k^\mu = \left(s^+,\; (1-x)\xP P_N^-,\; \bs\right), \qquad
  \bs = \bD - \bK, \qquad
  s^+ = \frac{(\bK - \bD)^2 + m^2}{2(1-x)\xP P_N^-}\,.
  \label{eq:spectator_kin}
\end{equation}
A central quantity throughout our calculation is the splitting scale
\begin{equation}
  W^2(\bK, \bD; x, m) \equiv \frac{x(\bK - \bD)^2 + m^2}{1-x}\,,
  \label{eq:virtuality_scale}
\end{equation}
which reduces to $\Omega^2 = \frac{x}{1-x}(\bK-\bD)^2$ for gluons (and to $M^2 = \frac{x}{1-x}K_\perp^2$ at $\bD = 0$) and to $\omega^2 = \frac{x(\bK-\bD)^2 + m^2}{1-x}$ for massive quarks.

In the covariant (or projectile $A^+ = 0$) gauge, the Lorentz-contracted nuclear target is represented by the shockwave background $A_{\mathrm{cov}}^-(x^+,\bx) = \delta(x^+)\alpha(\bx)$ with $A_{\mathrm{cov}}^+ = A_{\mathrm{cov}}^i = 0$. Eikonal propagation through this background generates the path-ordered fundamental and adjoint Wilson lines,
\begin{align}
  V(\bx) &= \mathcal{P}\exp\!\left(-ig\int_{-\infty}^{+\infty}\!\dd z^+\, t^a A_{\mathrm{cov}}^{-,a}(z^+, \bx)\right), \nonumber\\
  U(\bx) &= \mathcal{P}\exp\!\left(-ig\int_{-\infty}^{+\infty}\!\dd z^+\, T^a A_{\mathrm{cov}}^{-,a}(z^+, \bx)\right).
\end{align}
We now transform to the target light-cone gauge $A_{\mathrm{LC}}^- = 0$ via $\psi_{\mathrm{LC}} = \mathcal{U}\psi_{\mathrm{cov}}$ and $A_{\mathrm{LC}}^\mu = \mathcal{U} A_{\mathrm{cov}}^\mu\mathcal{U}^\dagger - \frac{i}{g}\mathcal{U}\partial^\mu\mathcal{U}^\dagger$, understood by first taking a smooth shockwave profile of finite longitudinal width $L^+$ and then sending $L^+ \to 0^+$ at the end. Imposing the future boundary condition $\mathcal{U}(+\infty,\bx) = \bm{1}$ fixes the gauge rotation in the zero-thickness limit to $\mathcal{U}(x^+,\bx) = \theta(x^+)\bm{1} + \theta(-x^+)V(\bx)$. The future-pointing gauge link then collapses to unity, and the shockwave is encoded in an $x^+$-independent pure-gauge transverse field supported in $x^+ < 0$:
\begin{align}
  \mathcal{L}_{[+\infty,x]}^{\mathrm{LC}}(\bx) &= \bm{1}, &
  A_{\mathrm{LC}}^i(x^+, \bx) &= \theta(-x^+)\frac{i}{g}V(\bx)\partial_i V^\dagger(\bx), \nonumber\\
  D_i^{\mathrm{LC}}\big|_{x^+<0} &= V(\bx)\partial_i V^\dagger(\bx).
  \label{eq:pure_gauge}
\end{align}
Under this smooth-layer transformation, the non-Abelian field strength transforms covariantly, $F_{\mathrm{LC}} = \mathcal{U} F_{\mathrm{cov}}\mathcal{U}^\dagger$. In the thin-shockwave limit with $V = e^{-ig\alpha}$, one finds $F_{\mathrm{LC}}^{-i} = -\frac{i}{g}\delta(x^+)V\partial_i V^\dagger = \delta(x^+)(\partial_i\alpha - \frac{ig}{2}[\alpha,\partial_i\alpha] + \cdots)$, which agrees with $F_{\mathrm{cov}}^{-i}$ at linear order in $\alpha$ while retaining full non-Abelian covariance.

To evaluate the operator matrix elements in the shockwave background, we normalize the nucleon states as $\langle P_N'|P_N\rangle = 2P_N^-(2\pi)^3\delta(P_N'^--P_N^-)\delta^{(2)}(\bm{P}_N'-\bm{P}_N)$, assume conservation of the target transverse coordinate in the eikonal approximation with $2\sqrt{P_N^- P_N'^-} \simeq 2P_N^-$ at small $\xP$ (cf.\ Eqs.~(2.11)--(2.14) of Ref.~\cite{Bhattacharya:2025}), and average over the shockwave center $(b^+, \bb)$ against the target plane waves. For a local field insertion $\hat{\mathcal{O}}(x)$ (with its future gauge link understood), translational invariance gives the shift lemma
\begin{align}
  \langle X(k_s), P_N' | \hat{\mathcal{O}}(0) | P_N \rangle
  &= 2P_N^- \int \dd b^+\,\dd^2\bb\, e^{-i\Delta^- b^+ + i\bD\cdot\bb}\, \langle X(k_s) | \hat{\mathcal{O}}(0) | 0 \rangle_{\text{SW at }(b^+,\bb)} \nonumber\\
  &= 2P_N^- \int \dd x^+\,\dd^2\bx\, e^{i k^- x^+ - i\bK\cdot\bx}\, \langle X(k_s) | \hat{\mathcal{O}}(x^+, 0, \bx) | 0 \rangle_{\text{SW at }0} \nonumber\\
  &\equiv 2P_N^-\, \mathcal{A}_X(k; k_s)\,.
  \label{eq:shift_lemma}
\end{align}
In what follows, we compute these field-insertion matrix elements directly without constructing the full target light-front wavefunction.

\subsection{Massive quark DTMD in \texorpdfstring{$A^- = 0$}{A-=0} gauge}

We begin with the quark DTMD. Translating the Collins--Soper operator definition (Eq.~(1) of Ref.~\cite{Hatta:2022lzj}) into our left-moving target coordinates and using the small-$\xP$ recoil phase space $\dd\xP\,\dd^2\bD/[2(1-\xP)] \simeq \dd\xP\,\dd^2\bD/2$, we have
\begin{align}
  \frac{\dd f_q^{\mathrm{D}}(\xop, \bK; \xP, \bD)}{\dd\xP\,\dd^2\bD}
  &= \frac{1}{2(2\pi)^3} \int \frac{\dd\xi^+\,\dd^2\bm{\xi}}{(2\pi)^3}\, e^{-i k^-\xi^+ + i\bK\cdot\bm{\xi}} \nonumber\\
  &\quad \times \sum_X
  \langle P_N | \bar{\psi}_{\mathrm{LC}}(\xi)\frac{\gamma^-}{2} | X, P_N' \rangle
  \langle X, P_N' | \psi_{\mathrm{LC}}(0) | P_N \rangle\,.
  \label{eq:quark_op_def}
\end{align}
In the pure-gauge background of Eq.~\eqref{eq:pure_gauge}, the Dirac equation $(i\gamma^+\partial_+ + i\gamma^-\partial_- + i\gamma^i D_i^{\mathrm{LC}} - m)\psi_{\mathrm{LC}} = 0$ admits free outgoing antiquark plane waves $e^{i k_s\cdot x}v(k_s, h_s)$ in the future region $x^+ > 0$. In the past region $x^+ < 0$, its eigenmodes are the gauge-rotated waves $V(\bx)e^{i s^+ x^- + i p_{\mathrm{on}}^- x^+ - i\bp\cdot\bx}$ with on-shell energy $p_{\mathrm{on}}^- = (\bp^2+m^2)/(2s^+)$. Because $A_{\mathrm{LC}}^- = 0$ contains no $\delta(x^+)$ singularity, the good spinor component $P_- \psi_{\mathrm{LC}}$ (with $P_- = \frac{1}{2}\gamma^-\gamma^+$) is continuous across $x^+ = 0$. Projecting the $x^+ = 0^+$ outgoing state onto the complete $x^+ < 0$ pure-gauge eigenbasis gives the exact past-side solution,
\begin{equation}
  \begin{aligned}
  \psi_{\mathrm{LC}, k_s}(x)\Big|_{x^+<0}
  &= V(\bx)\int\dd^2\bz\int\frac{\dd^2\bp}{(2\pi)^2}\,
  e^{i s^+ x^- + i p_{\mathrm{on}}^- x^+ - i\bp\cdot(\bx-\bz) - i\bs\cdot\bz} \\
  &\quad \times \frac{(\not{p}_{\mathrm{on}}-m)\gamma^+}{2 s^+}\,V^\dagger(\bz)\,v(k_s, h_s)\,.
  \end{aligned}
  \label{eq:psi_LC_exact}
\end{equation}

Inserting Eq.~\eqref{eq:psi_LC_exact} into Eq.~\eqref{eq:shift_lemma} and integrating over $x^+ \in (-\infty, +\infty)$ produces $i/(k^- + s^-)$ from $x^+ > 0$ and $-i/(k^- + p_{\mathrm{on}}^-)$ from $x^+ < 0$, where the energy denominator reads
\begin{equation}
  k^- + p_{\mathrm{on}}^- = \frac{\xP P_N^-}{(\bK-\bD)^2 + m^2}\Big[(1-x)(\bp^2 + m^2) + x\big((\bK-\bD)^2 + m^2\big)\Big]\,.
  \label{eq:quark_denom}
\end{equation}
Following Ref.~\cite{Caucal:2026}, we introduce the Fourier transform of the fundamental dipole $S$-matrix,
\begin{equation}
  \mathcal{D}(\bq, \xP, \bD) \equiv \int\frac{\dd^2\br}{(2\pi)^2}\frac{\dd^2\bb}{(2\pi)^2}\,
  e^{-i\bq\cdot\br - i\bD\cdot\bb}\,\frac{1}{N_c}\left\langle \Tr\!\left[V(\bb+\br/2)V^\dagger(\bb-\br/2)\right] \right\rangle_{\xP}\,,
  \label{eq:dipole_ft}
\end{equation}
which obeys the unitarity sum rule $\int\dd^2\bq\,\mathcal{D}(\bq,\xP,\bD) = \delta^{(2)}(\bD)$ by virtue of $S(\bm{0},\bb) = 1$. The transverse coordinate integrations fix $\bp = -(\bP - \bq) \equiv -\bp_q$, where $\bP \equiv \bK - \bD/2$ is the momentum conjugate to the dipole separation. Summing over the antiquark helicity $h_s$ yields the Dirac trace
\begin{equation}
  \Tr\!\left[(\not{k}_s - m)\frac{\gamma^+(\not{p}'_{\mathrm{on}}-m)}{2 s^+}\frac{\gamma^-}{2}\frac{(\not{p}_{\mathrm{on}}-m)\gamma^+}{2 s^+}\right]
  = \frac{\bp_q\cdot\bp_{q'} + m^2}{s^+}\,.
  \label{eq:dirac_trace}
\end{equation}
Combining Eq.~\eqref{eq:shift_lemma} with the spectator phase space $\dd s^-\,\dd^2\bs/[2s^-(2\pi)^3]$, the fundamental colour factor $N_c$, and the normalization factor $\xop\xP = x\xP^2$, we obtain the massive quark DTMD density $F_q \equiv \dd x q_{\mathbb{P}}/(\dd^2\bK\,\dd^2\bD)$ in momentum space:
\begin{align}
  F_q(x, \xP, \bK, \bD; m)
  &= \frac{N_c x}{2\pi^2}\int\dd^2\bq\int\dd^2\bq'\,\mathcal{D}(\bq,\xP,\bD)\,\mathcal{D}^*(\bq',\xP,\bD)\,
  \mathcal{T}_q(\bK, \bq, \bq', \bD; x, m)\,,
  \label{eq:quark_dtmd_mom}
\end{align}
where $\mathcal{T}_q = T_q(\bq,\bq') + T_q(\bq_0,\bq_0) - T_q(\bq_0,\bq') - T_q(\bq,\bq_0)$ and the elementary kernel is
\begin{equation}
  T_q(\bK, \bq, \bq', \bD; x, m)
  = \frac{(\bK-\bD)^2 + m^2}{(1-x)\bp_q^2 + x(\bK-\bD)^2 + m^2}
    \frac{m^2 + \bp_q\cdot\bp_{q'}}{(1-x)\bp_{q'}^2 + x(\bK-\bD)^2 + m^2}\,.
  \label{eq:Tq_kernel}
\end{equation}
Changing the subtraction point between any two regular choices satisfying $\bq_0(\bm 0)=\bm 0$ (such as $\bq_0 = -\bD/2$, $\bm{0}$, or $+\bD/2$) shifts each convolved amplitude before squaring by $\delta^{(2)}(\bD)[f(\bP-\bq_a) - f(\bP-\bq_b)] = 0$, leaving the result invariant. For $\bq_0=\bm 0$, the density in Eq.~\eqref{eq:quark_dtmd_mom} reproduces the $\dd^2\bD$ integrand of Eqs.~(C.17)--(C.19) in Ref.~\cite{Caucal:2026}.

\subsection{Open-index gluon DTMD tensor: thin-shockwave matching in \texorpdfstring{$A^- = 0$}{A-=0} gauge}

We now turn to the open-index gluon DTMD tensor ($n, r \in \{1,2\}$). In $A_{\mathrm{LC}}^- = 0$ gauge, where $\mathcal{L}_{[+\infty,x]}^{\mathrm{LC}} = \bm{1}$ and the linearized field strength reduces to $\delta F_{\mathrm{LC}}^{-r} = \partial_+ a^r$ with $a^\mu \equiv \delta A_{\mathrm{LC}}^\mu$, the operator definition (omitting the extraneous $\gamma^+$ in Eq.~(2) of Ref.~\cite{Hatta:2022lzj}) reads
\begin{align}
  \frac{\dd f_g^{\mathrm{D}, nr}(\xop, \bK; \xP, \bD)}{\dd\xP\,\dd^2\bD}
  &= \frac{1}{2(2\pi)^3}\frac{1}{\xop P_N^-}\int\frac{\dd\xi^+\,\dd^2\bm{\xi}}{(2\pi)^3}\,e^{-i k^-\xi^+ + i\bK\cdot\bm{\xi}} \nonumber\\
  &\quad \times \sum_X
  \langle P_N | \partial_+ a_a^n(\xi) | X, P_N' \rangle
  \langle X, P_N' | \partial_+ a_a^r(0) | P_N \rangle\,.
  \label{eq:gluon_op_def}
\end{align}
For a free on-shell gluon mode of momentum $p^\mu = (s^+, \bp^2/(2s^+), \bp)$, choosing the polarization basis obtained by a gauge shift from $a^+=0$ to $a^-=0$ at $\bp\neq\bm 0$ introduces the orthogonal reflection matrix $R^{ij}(\bp) \equiv \delta^{ij} - 2 p^i p^j/\bp^2$ (with $R^2 = \bm{1}$ and $\Tr\,R = 0$):
\begin{equation}
  \epsilon_{\mathrm{LC}}^i(p) = R^{ij}(\bp)\epsilon_\sigma^j\,, \qquad
  i p_{\mathrm{on}}^- \epsilon_{\mathrm{LC}}^i(p) = \frac{i}{2 s^+}\big(\bp^2\delta^{ij} - 2 p^i p^j\big)\epsilon_\sigma^j\,.
  \label{eq:direct_a_minus_gluon}
\end{equation}

The transverse fluctuation $a^i$ can jump across the shockwave even though the good quark component $P_-\psi_{\mathrm{LC}}$ is continuous. We use $[f]_0=f(0^+)-f(0^-)$ and first work at finite layer width $L^+$. Following Eqs.~(25)--(35) and~(41)--(46) of Ref.~\cite{Epelbaum:2013waa}, we take a straight eikonal source with only $J^-$ nonzero and impose $j^+=j^i=0$ throughout the layer. Our conventions are $D_\mu X=\partial_\mu X+ig[A_\mu,X]$ and $D_\mu F^{\mu\nu}=gJ^\nu$, with $j^\nu=\delta J^\nu$. Write $E^i=F^{-i}=\partial^-A^i$ and $\eta=(\partial^+)^{-1}a^+$ at fixed $s^+>0$. Since $\partial^+J^-=0$, the background field equation and current conservation give
\begin{equation}
  gJ^-=D^iE^i,\qquad \partial^+j^-=-ig[a^+,J^-],\qquad j^-=ig[J^-,\eta]\,.
\end{equation}
The $\nu=-$ component of the linearized Yang--Mills equation in $A^-=a^-=0$ gauge reads
\begin{equation}
  \partial^-\!\left(\partial^-a^++D_i a^i\right)=-2ig[E^i,a^i]-g j^- ,
  \qquad D^i=-D_i\,.
\end{equation}
The $\nu=+$ equation gives $\partial^+\partial^- a^+=D^iD^i a^+-\partial^+D^i a^i$. For bounded modes at fixed $s^+>0$ the right-hand side has no layer singularity, so $a^+$ is continuous. The singular terms in the transverse equation combine to give $2\partial^+\partial^-a^i=2ig[E^i,a^+]+\mathcal{O}(1)$, so $\partial^-a^i=ig[E^i,\eta]+\mathcal{O}(1)$ and $b^i=a^i-D^i\eta$ is continuous as well. Expanding the derivative in the constraint and substituting this transverse equation, we find
\begin{equation}
  (\partial^-)^2a^+
  = ig[D^iE^i,\eta]-g j^- -ig[E^i,b^i]+\mathcal{O}(1)
  = -ig[E^i,b^i]+\mathcal{O}(1)\,.
\end{equation}
Here $\mathcal{O}(1)$ denotes terms bounded as $L^+\to0^+$. Integration over $x^+$ then gives
\begin{align}
  [a^+]_0 &=0,\qquad [a^i]_0=ig\big[[A^i]_0,(\partial^+)^{-1}a^+(0)\big],\nonumber\\
  [\partial^-a^+]_0 &=-ig\big[[A^i]_0,b^i(0)\big]\,,
  \label{eq:ym_jump}
\end{align}
where $\partial^+ = i s^+$ on the spectator mode and $b^i \equiv a^i - D^i(\partial^+)^{-1}a^+$ is the continuous field combination across $x^+ = 0$, which satisfies the free wave equation $\square b^i = 0$ once the pure-gauge rotation $U^\dagger$ is factored out in $x^+ < 0$. Taking the future outgoing free wave $b^i(x^+>0) = e^i e^{i s\cdot x}$ (so that $a^+(0) = -2s^+(\bs\cdot\bm{e})/\bs^2$) and expanding the past-side field on the adjoint pure-gauge basis $\{U(\bx)e^{-i\bp\cdot\bx}\}$, each mode $\bp$ in $x^+ < 0$ reads (omitting the common transverse phase and the adjoint Wilson-line factor $U(\bx)U^\dagger(\bz)$)
\begin{equation}
  a_{\bp}^i(x^+) = \left[ e^{i p_{\mathrm{on}}^- x^+} R^{ij}(\bp) + 2 p^i\!\left(\frac{p^j}{\bp^2} - \frac{s^j}{\bs^2}\right) \right] e^j\,.
  \label{eq:ym_past_mode}
\end{equation}
At $x^+ = 0$, $a^i(0^+) - a^i(0^-) = 2(p^i - s^i)(\bs\cdot\bm{e})/\bs^2 \leftrightarrow 2i(U\partial_i U^\dagger)(\bs\cdot\bm{e})/\bs^2$, which satisfies the transverse jump in Eq.~\eqref{eq:ym_jump} identically. The associated longitudinal component is $a^+_{\bp}=-2s^+[(e^{ip_{\mathrm{on}}^-x^+}-1)\bp/\bp^2+\bs/\bs^2]\cdot\bm e$, which is continuous at $x^+ = 0$ and gives $[\partial^- a^+]_0 = i(\bp-\bs)\cdot\bm e$, matching $-ig[[A^i]_0, b^i(0)]$ in Eq.~\eqref{eq:ym_jump} identically.

Applying the field-strength derivative $\partial_+$ in Eq.~\eqref{eq:gluon_op_def} annihilates the $x^+$-independent second term of Eq.~\eqref{eq:ym_past_mode}. At the same time, the discontinuity across $x^+ = 0$ produces a contact term $\delta(x^+)[a^i]_0$ linear in the single background matrix $[A^i]_0$. Upon performing the coherent colour-singlet average at the amplitude level, $\langle[A^i]_0\rangle = 0$, so this contact term vanishes identically. This cancellation relies specifically on coherent colour-singlet averaging and $s^+ > 0$; it does not cover incoherent diffraction or $s^+ = 0$ zero modes.

Retaining the propagating contribution together with the free future subtraction (supported at $\bD = 0$, where $\bK = \bP$), integrating over $x^+$, summing over transverse polarizations and adjoint colours ($N_c^2 - 1$), and multiplying by $\xop\xP$, we obtain the open-index gluon DTMD tensor. Note that in Eq.~\eqref{eq:gluon_op_def} the index $n$ sits on the conjugate amplitude $\langle P_N | \partial_+ a_a^n(\xi) | X, P_N' \rangle$ while $r$ sits on the right-hand amplitude $\langle X, P_N' | \partial_+ a_a^r(0) | P_N \rangle$; to match the index convention of Eq.~(D.7) in Ref.~\cite{Caucal:2026}, we define $G^{nr} \equiv \xop\xP\,\dd f_g^{\mathrm{D}, rn}/(\dd\xP\,\dd^2\bD)$ (the transpose of Eq.~\eqref{eq:gluon_op_def}, which has the same trace and symmetric traceless part and differs only in the sign of any antisymmetric component for complex dipole weights). Using the evenness of the adjoint dipole in its relative coordinate to write $\bp_q = \bP + \bq$, we find
\begin{align}
  G^{nr}(x, \xP, \bK, \bD) &\equiv \frac{\dd x G_{\mathbb{P}}^{nr}}{\dd^2\bK\,\dd^2\bD} \nonumber\\
  &= \frac{(N_c^2 - 1)(1-x)}{4\pi^2}\int\dd^2\bq\int\dd^2\bq'\,\mathcal{D}_A(\bq,\xP,\bD)\,\mathcal{D}_A^*(\bq',\xP,\bD) \nonumber\\
  &\quad \times \left[\frac{2 K^n K^m - K_\perp^2\delta^{nm}}{(1-x)K_\perp^2 + x(\bK-\bD)^2} - \frac{2 p_q^n p_q^m - \bp_q^2\delta^{nm}}{(1-x)\bp_q^2 + x(\bK-\bD)^2}\right] \nonumber\\
  &\quad \times \left[\frac{2 K^r K^m - K_\perp^2\delta^{rm}}{(1-x)K_\perp^2 + x(\bK-\bD)^2} - \frac{2 p_{q'}^r p_{q'}^m - \bp_{q'}^2\delta^{rm}}{(1-x)\bp_{q'}^2 + x(\bK-\bD)^2}\right]\,,
  \label{eq:gluon_dtmd_mom}
\end{align}
reproducing Eq.~(D.7) of Ref.~\cite{Caucal:2026} identically. For a real adjoint dipole invariant under rotations about the beam axis, evenness in $\bR$ also implies evenness in $\bb$, so the momentum convolution is real and the antisymmetric part of $G^{nr}$ vanishes as well.

\section{Analytic equivalence to the dipole picture}
\label{sec:equivalence}

Having derived the quark and gluon DTMDs in momentum space from the target-gauge operator definitions, we now prove their analytic equivalence to both the momentum-space expressions of Ref.~\cite{Hatta:2022lzj} and the coordinate-space dipole LCPT expressions of Refs.~\cite{Iancu:2022lcw,Hauksson:2024bvv}.

\subsection{Exact trace--traceless reduction of the momentum-space gluon kernel}

In Eqs.~(7)--(8) of Ref.~\cite{Hatta:2022lzj}, the gluon DTMD at $\bD_\perp = 0$ is written as (with $k'_{i\perp} = k_\perp - k_{i\perp}$, $\beta \equiv x$, and prefactor $\xop = \beta\xP$)
\begin{equation}
  \begin{aligned}
  \xop\frac{\dd f_g^{\mathrm{D}}(\beta, k_\perp; \xP)}{\dd\YP\,\dd t}
  &= \int\dd^2 k_{1\perp}\,\dd^2 k_{2\perp}\, G_{\xP}(k_{1\perp}, \Delta_\perp)\, G_{\xP}(k_{2\perp}, \Delta_\perp) \\
  &\quad \times \frac{N_c^2 - 1}{\pi(1-\beta)}\,\mathcal{T}_g^{\mathrm{op}}(k_\perp, k_{1\perp}, k_{2\perp})\,,
  \end{aligned}
  \label{eq:hxy_eq7}
\end{equation}
with $\mathcal{T}_g^{\mathrm{op}} = T_g^{\mathrm{op}}(k_{1\perp},k_{2\perp}) - T_g^{\mathrm{op}}(0,k_{2\perp}) - T_g^{\mathrm{op}}(k_{1\perp},0) + T_g^{\mathrm{op}}(0,0)$ and
\begin{equation}
  T_g^{\mathrm{op}}(k_\perp, k_{1\perp}, k_{2\perp})
  = \frac{\beta(1-\beta)k_\perp^2\frac{k'^2_{1\perp} + k'^2_{2\perp}}{2} + (1-\beta)^2(k'_{1\perp}\cdot k'_{2\perp})^2 + \frac{\beta^2 k_\perp^4}{2}}{\big[\beta k_\perp^2 + (1-\beta)k'^2_{1\perp}\big]\big[\beta k_\perp^2 + (1-\beta)k'^2_{2\perp}\big]}\,.
  \label{eq:hxy_eq8}
\end{equation}
At first sight, the numerator of Eq.~\eqref{eq:hxy_eq8} looks different from the purely traceless spin-2 kernel of Eq.~\eqref{eq:gluon_dtmd_mom}. However, combining Eqs.~(A4) and~(A5) of Ref.~\cite{Hatta:2022lzj} yields the $2\times 2$ symmetric tensor
\begin{equation}
  \mathcal{M}^{\nu\alpha}(k_\perp, k_{1\perp})
  \equiv \frac{\beta k_\perp^2\delta^{\nu\alpha} + 2(1-\beta)k'^\nu_{1\perp} k'^\alpha_{1\perp}}{\beta k_\perp^2 + (1-\beta)k'^2_{1\perp}}
  = \underbrace{\delta^{\nu\alpha}}_{\text{constant}}
  + \underbrace{(1-\beta)\frac{2 k'^\nu_{1\perp} k'^\alpha_{1\perp} - k'^2_{1\perp}\delta^{\nu\alpha}}{\beta k_\perp^2 + (1-\beta)k'^2_{1\perp}}}_{\equiv\,\mathcal{S}^{\nu\alpha}(k_\perp, k_{1\perp}),\;\Tr(\mathcal{S})=0}\,,
  \label{eq:trace_decomp}
\end{equation}
which obeys $\frac{1}{4}\Tr[\mathcal{M}(k_{1\perp})\mathcal{M}(k_{2\perp})] = T_g^{\mathrm{op}}(k_\perp, k_{1\perp}, k_{2\perp})$. Because the trace term $\delta^{\nu\alpha}$ is independent of the dipole momentum $k_{1\perp}$, it cancels identically in $\mathcal{M}(k_{1\perp}) - \mathcal{M}(0) = \mathcal{S}(k_{1\perp}) - \mathcal{S}(0)$, leaving purely the traceless spin-2 structure:
\begin{equation}
  \mathcal{T}_g^{\mathrm{op}}(k_\perp, k_{1\perp}, k_{2\perp})
  = \frac{1}{4}\Big[\mathcal{S}^{\nu\alpha}(k_\perp, 0) - \mathcal{S}^{\nu\alpha}(k_\perp, k_{1\perp})\Big]
  \Big[\mathcal{S}^{\nu\alpha}(k_\perp, 0) - \mathcal{S}^{\nu\alpha}(k_\perp, k_{2\perp})\Big]\,.
  \label{eq:Tg_traceless_exact}
\end{equation}
To compare the overall normalizations, note that for $\YP=\ln(1/\xP)$ we use positive bin widths $|\dd\YP|=|\dd\xP|/\xP$, while azimuthal integration over the recoil gives $\dd^2\bD=\tfrac12(1-\xP)\dd|t|\,\dd\phi_\Delta$. At leading power in small $\xP$, the density on the left-hand side of Eq.~\eqref{eq:hxy_eq7} therefore equals $\pi\langle F_g\rangle_{\phi_\Delta}$, where $F_g \equiv G^{ii}$. With this conversion, Eqs.~\eqref{eq:hxy_eq7} and~\eqref{eq:gluon_dtmd_mom} agree identically at $\bD = 0$.

\subsection{Master convolution theorem, distributional transforms, and triple-Bessel identities}

To pass from momentum space to the coordinate-space colour dipole representation, consider any momentum-space splitting kernel $f(\bp)$ with two-dimensional Fourier transform $\tilde{f}(\bR) = \int\frac{\dd^2\bp}{(2\pi)^2}e^{i\bp\cdot\bR}f(\bp)$. Writing $S(\bR,\bb) = 1 - T(\bR,\bb)$ in Eq.~\eqref{eq:dipole_ft} and using the unitarity relation $\int\dd^2\bq\,\mathcal{D}(\bq,\xP,\bD) = \delta^{(2)}(\bD)$, we obtain the master convolution identity
\begin{align}
  &\int\dd^2\bq\,\mathcal{D}(\bq,\xP,\bD)\Big[f(\bK) - f(\bP - \bq)\Big] \nonumber\\
  &\quad = \int\frac{\dd^2\bb}{(2\pi)^2}\,e^{-i\bD\cdot\bb}\int\dd^2\bR\,e^{-i\bP\cdot\bR}\,\tilde{f}(\bR)\,T(\bR,\bb)\,,
  \label{eq:master_theorem}
\end{align}
where $\bP = \bK - \bD/2$.

The coordinate-space kernels for all three spin structures follow from the scalar propagator $F(\bR) = \frac{1}{2\pi}K_0(W R_\perp)$. For the spin-0 and spin-1 quark terms, one immediately finds $\tilde{f}_0(\bR;W) = F(\bR)$ and $\tilde{f}_1^i(\bR;W) = -i\partial_i F(\bR) = \frac{i}{2\pi}\frac{R^i}{R_\perp}W K_1(W R_\perp)$. For the spin-2 gluon kernel, applying the traceless operator $(-2\partial_n\partial_m + \delta^{nm}\nabla_R^2)$ to $F(\bR)$ must be treated distributionally at $\bR = \bm{0}$. The contact term $-\frac{1}{2}\delta^{nm}\delta^{(2)}(\bR)$ from $\partial_n\partial_m F$ cancels identically against that from $\nabla_R^2 F$, and the Bessel identity $K_0''(z) - K_0'(z)/z = K_2(z)$ gives, for $R_\perp > 0$,
\begin{equation}
  \tilde{f}_2^{nm}(\bR; W) = \frac{1}{\pi}\left(\frac{\delta^{nm}}{2} - \frac{R^n R^m}{R_\perp^2}\right) W^2 K_2(W R_\perp)\,.
  \label{eq:spin2_ft}
\end{equation}
This kernel is understood as a rotationally symmetric principal value at $R_\perp = 0$. Equivalently, it follows from Abel regularization, $\int_0^\infty\dd p\,p J_2(pR) - W^2\int_0^\infty\dd p\,\frac{pJ_2(pR)}{p^2+W^2} = \frac{2}{R^2} - W^2[\frac{2}{W^2R^2}-K_2(WR)] = W^2 K_2(WR)$, and is locally integrable against any physical dipole amplitude $T_g(R) = \mathcal{O}(R^2|\ln R|)$.

In the forward limit of a homogeneous, isotropic target, we write $\mathcal{D}(\bq,\xP,\bD) = \delta^{(2)}(\bD)\overline{\mathcal{D}}(\bq)$ with $\int\dd^2\bq\,\overline{\mathcal{D}}(\bq) = 1$. Integrating the squared amplitude over $\dd^2\bD$ with the finite transverse target area $S_\perp$ as regulator yields one factor $\delta^{(2)}(\bm{0}) = S_\perp/(2\pi)^2$. Contracting Eq.~\eqref{eq:gluon_dtmd_mom} with $\Tr[(\hat{\bK}\hat{\bK}-\frac{1}{2}\bm{1})^2]=\frac{1}{2}$ and applying the area and recoil conversions reproduces Eqs.~(4.18) and~(4.24) of Ref.~\cite{Iancu:2022lcw} identically:
\begin{equation}
  \begin{aligned}
  \frac{\dd x G_{\mathbb{P}}(x, \xP, K_\perp^2)}{\dd^2\bK}
  &= \frac{S_\perp(N_c^2 - 1)}{4\pi^3}\frac{\big[\mathcal{G}(K_\perp, x, \YP)\big]^2}{2\pi(1-x)}\,, \\
  \mathcal{G}(K_\perp, x, \YP) &= M^2\int_0^\infty\!\dd R\,R\,J_2(K_\perp R)\,K_2(M R)\,T_g(R, \YP)\,,
  \end{aligned}
  \label{eq:gluon_coord_exact}
\end{equation}
with $M^2 = \frac{x}{1-x}K_\perp^2$. In the same way, Eq.~\eqref{eq:quark_dtmd_mom} at $m = 0$ reproduces Eqs.~(2.34)--(2.35) of Ref.~\cite{Hauksson:2024bvv}.

Furthermore, as derived by unit-circle contour integration in Appendix~\ref{app:contour}, the azimuthally integrated momentum-space expressions in Eqs.~(C1)--(C2) of Ref.~\cite{Hatta:2022lzj} are equated \emph{pointwise} at fixed dipole momentum $q_\perp$ to the coordinate-space Bessel integrals by two exact triple-Bessel identities. For $k_\perp > 0$, $0 < \beta < 1$, and $A = k_\perp^2 + (1-\beta)q_\perp^2$, $B = 2(1-\beta)k_\perp q_\perp$, $d = \sqrt{A^2 - B^2}$, and $M = \sqrt{\frac{\beta}{1-\beta}}\,k_\perp$, they read
\begin{align}
  &M^2\int_0^\infty\!\dd R\,R\,J_1(k_\perp R)K_1(MR)\big[1 - J_0(q_\perp R)\big] \nonumber\\
  &\quad = \frac{1}{2}\sqrt{\frac{\beta}{1-\beta}}\!\left[1 - 2\beta + \frac{(1-\beta)q_\perp^2 - (1-2\beta)k_\perp^2}{d}\right],
  \label{eq:triple_bessel_q} \\
  &M^2\int_0^\infty\!\dd R\,R\,J_2(k_\perp R)K_2(MR)\big[1 - J_0(q_\perp R)\big] \nonumber\\
  &\quad = \frac{1}{2(1-\beta)}\!\left[\beta^2 + (1-\beta)^2 + \frac{q_\perp^2}{k_\perp^2}(1-\beta)
  - \frac{\big((1-2\beta)k_\perp^2 - (1-\beta)q_\perp^2\big)^2 + 2\beta(1-\beta)k_\perp^4}{k_\perp^2 d}\right].
  \label{eq:triple_bessel_g}
\end{align}
Equations~\eqref{eq:triple_bessel_q}--\eqref{eq:triple_bessel_g} hold independently of any dipole model and resolve Footnote~3 of Ref.~\cite{Iancu:2022lcw}.

\section{Massive quarks and finite momentum transfer}
\label{sec:massive_recoil}

Applying the master convolution identity~\eqref{eq:master_theorem} to Eqs.~\eqref{eq:quark_dtmd_mom} and~\eqref{eq:gluon_dtmd_mom} yields unified coordinate-space representations at arbitrary transverse momentum transfer $\bD_\perp \neq 0$ and quark mass $m \ge 0$. For a homogeneous target, carrying out the $\dd^2\bD$ integration with the transverse area regulator as in Eq.~\eqref{eq:gluon_coord_exact}, the massive quark DTMD~\eqref{eq:quark_dtmd_mom} reproduces Eq.~(4.54) of Ref.~\cite{Caucal:2026}:
\begin{equation}
  \frac{\dd x q_{\mathbb{P}}(x,\xP,K_\perp,m)}{\dd^2\bK}
  = \frac{S_\perp N_c}{8\pi^4}\frac{x}{1-x}\frac{K_\perp^2 + m^2}{x K_\perp^2 + m^2}
  \left[\mathcal{Q}_1^2(\omega, K_\perp) + \frac{(1-x)m^2}{x K_\perp^2 + m^2}\mathcal{Q}_0^2(\omega, K_\perp)\right],
  \label{eq:quark_coord_exact}
\end{equation}
where $\mathcal{Q}_\nu(\omega,K_\perp) = \omega^2\int_0^\infty\dd R\,R\,J_\nu(K_\perp R)K_\nu(\omega R)T_q(R)$ and $\omega^2 = (xK_\perp^2+m^2)/(1-x)$. The first term corresponds to the spin-1 (orbital) transition present in the massless limit, while the second, spin-0 term is proportional to $m^2$ and dominates at small $K_\perp \lesssim m$.

At finite momentum transfer $\bD \neq 0$, both the massive quark and gluon kernels agree identically with the momentum-space results in Appendices~C and~D of Ref.~\cite{Caucal:2026}. In coordinate space, our expressions also match Eqs.~(6.35) and~(6.40) of Ref.~\cite{Bhattacharya:2025} for the gluon and the \emph{massless} quark channels. Specifically, expressing the dipole endpoints in terms of the dipole midpoint $\bb = (\bx_1+\bx_2)/2$ identifies $\bk + \bD_{\mathrm{SW}}/2 = \bK - \bD/2 \equiv \bP$, with the massless Bessel scale $W = \sqrt{x/(1-x)}\,|\bK-\bD|$. Here we restrict to a spin-zero target or a spin-independent diagonal dipole amplitude (so that the final-state target helicity sum in Eqs.~(6.5), (6.35), and~(6.40) of Ref.~\cite{Bhattacharya:2025} reduces to a single squared amplitude; if target spin dependence is kept, one must sum the squared transition amplitudes $\frac{1}{2}\sum_{\lambda,\lambda'}|\mathcal{A}_{\lambda'\lambda}|^2$ over initial and final helicities). Under this convention, the $1/(16\pi^2)$ prefactor in Eq.~(6.5) of Ref.~\cite{Bhattacharya:2025} differs from our $1/[2(2\pi)^3]$ by a factor of $\pi$, so at leading small-$\xP$ power our massless scalar densities $F_{q,g}$ are related to $f^{\mathrm{coh}}$ of Ref.~\cite{Bhattacharya:2025} by $F_i = (x\xP^2/\pi)f_i^{\mathrm{coh}}$ ($i = q, g$).

Physically, the transverse momentum transfer $\bD$ enters the finite-recoil DTMD in three places: the impact-parameter Fourier phase $e^{-i\bD\cdot\bb}$, the dipole-midpoint momentum shift $\bP = \bK - \bD/2$, and the splitting scale $W^2 = m^2 + 2s^+k^-$ (the spectator itself remains on shell, $k_s^2 = m^2$). For massless partons ($m = 0$), approaching the collinear configuration $\bK = \bD \neq 0$ from $s^+ > 0$ drives $\Omega \to 0$, so that the gluon coordinate-space kernel approaches the finite limit $\Omega^2 K_2(\Omega R) \to 2/R^2$. Whether this produces a sharp peak in the gluon DTMD depends on the dipole convolution. In the factorized GBW model examined in Section~\ref{sec:numerics}, it leads to a pronounced collinear gluon enhancement while the massless quark density vanishes smoothly. For a heavy quark ($m > 0$), by contrast, the quark mass keeps the splitting scale strictly positive, $\omega^2 = m^2/(1-x) > 0$, regulating the collinear point $\bK = \bD$.

\section{Linear polarization and kinematic azimuthal correlations}
\label{sec:azimuthal}

We now use the complete finite-recoil kernels derived above to analyze the polarization and azimuthal structure of coherent DTMDs at $\bD_\perp \neq 0$, restricting throughout to $0 < x < 1$, $s^+ > 0$, and two physical transverse dimensions.

\subsection{Exact vanishing of the linearly polarized gluon DTMD at arbitrary \texorpdfstring{$\bD_\perp \neq 0$}{Delta != 0}}

Below Eq.~(D.7) of Ref.~\cite{Caucal:2026}, it was noted that at non-zero momentum transfer $\bD_\perp \neq 0$ the open-index gluon DTMD tensor $G^{nr}(x,\xP,\bK,\bD)$ of Eq.~\eqref{eq:gluon_dtmd_mom} might develop non-trivial tensorial structures beyond $\delta^{nr}$. Inspection of Eq.~\eqref{eq:gluon_dtmd_mom}, however, reveals a direct algebraic constraint: \emph{each} square bracket in the integrand is a $2\times 2$ \emph{symmetric traceless} matrix. Let $A$ and $B$ be any two $2\times 2$ complex symmetric traceless matrices, which may carry arbitrary complex dipole weights $\mathcal{D}_A(\bq,\xP,\bD)$ and $\mathcal{D}_A^*(\bq',\xP,\bD)$. Contracting over the unobserved spectator gluon polarization index $m$ gives the exact matrix identity
\begin{equation}
  A B^{\mathsf{T}} =
  \begin{pmatrix} a & b \\ b & -a \end{pmatrix}
  \begin{pmatrix} c & d \\ d & -c \end{pmatrix}
  = (ac + bd)\,\bm{1} + (ad - bc)\begin{pmatrix} 0 & 1 \\ -1 & 0 \end{pmatrix}.
  \label{eq:linear_pol_theorem}
\end{equation}
Because the right-hand side is purely a sum of an isotropic part ($\propto \bm{1}$) and an antisymmetric part ($\propto \epsilon^{nr}$), the symmetric traceless (linearly polarized) projection of $G^{nr}$ vanishes identically \emph{before performing the $\bq, \bq'$ integrations}:
\begin{equation}
  \frac{1}{2}\big(G^{nr} + G^{rn}\big) - \frac{1}{2}\delta^{nr} G^{ii} \equiv 0\,.
  \label{eq:h1perp_zero}
\end{equation}
This identity holds for arbitrary finite momentum transfer $\bD_\perp \neq 0$, arbitrary intrinsic angular correlations in the adjoint dipole $S$-matrix $S_g(\bR,\bb)$, and separately for every target helicity transition, generalizing the forward-kernel proof in Sec.~V, Eqs.~(38)--(41) of Ref.~\cite{Hatta:2024xy}. While a general complex dipole amplitude may still produce an antisymmetric component proportional to $(ad - bc)\epsilon^{nr}$, any symmetric unpolarized hard factor (such as diffractive dijet production) couples only to the scalar trace $F_g \equiv G^{ii}$. As shown in Section~\ref{sec:numerics}, the trace $F_g(\bK,\bD)$ can carry a sizable $\cos(2\phi_{K\Delta})$ modulation, but within this tree-level DTMD the modulation receives no contribution from linear gluon polarization.

\subsection{Exact elimination of kinematic azimuthal harmonics in \texorpdfstring{$(\bP, u)$}{(P, u)} variables}

When the DTMD is binned at fixed $(\bK, x)$, the recoil vector $\bD$ enters both the dipole-midpoint shift $\bP = \bK - \bD/2$ and the splitting scale $W^2 = [x(\bK-\bD)^2 + m^2]/(1-x)$. This generates large purely kinematic azimuthal modulations even when the target dipole has no intrinsic angular correlation. To separate kinematic recoil from target anisotropies, we introduce the shifted transverse momentum $\bP$ and the longitudinally boost-invariant scale variable $u$ (with $m=0$ for gluons or massless quarks, and $m > 0$ for heavy quarks):
\begin{equation}
  \bP \equiv \bK - \frac{\bD}{2}\,, \qquad
  L \equiv |\bK - \bD|^2 + m^2\,, \qquad
  u \equiv \frac{x}{1-x} L = 2 s^+ k^-\,, \qquad
  W^2 = m^2 + u\,.
  \label{eq:pu_vars}
\end{equation}
The transverse shift $\bK \mapsto \bP$ has unit Jacobian. At fixed $\bP$ and $\bD$, inverting $u = \frac{x}{1-x}L$ gives $x = u/(L+u)$ and $\dd x/x = (1-x)\,\dd u/u$, so the phase-space measure transforms as
\begin{equation}
  F_i\,\frac{\dd x}{x}\,\dd^2\bK = \widehat{F}_i\,\frac{\dd u}{u}\,\dd^2\bP\,, \qquad
  \widehat{F}_i \equiv (1 - x)\, F_i\,, \qquad i = q, g\,.
  \label{eq:pu_jacobian}
\end{equation}
Denoting $h \equiv \bp^2 + m^2$ with $\bp = \bP \mp \bq$ (and $h'$ for $\bq'$), the original energy denominator reads $D_{\bp} = (1-x)h + x L$. Choosing $\bq_0 = \bm{0}$ as the subtraction point (valid by $\int\dd^2\bq\,\mathcal{D}(\bq,\xP,\bD) = \delta^{(2)}(\bD)$), the prefactors multiplied by the Jacobian weight $1-x$ simplify identically to
\begin{equation}
  \frac{(1-x) x L}{D_{\bp} D_{\bp'}} = \frac{u}{(h + u)(h' + u)}\,, \qquad
  \left.\frac{(1-x)^2}{D_{\bp} D_{\bp'}}\right|_{m=0} = \frac{1}{(\bp^2 + u)(\bp'^2 + u)}\,.
  \label{eq:delta_free_kernels}
\end{equation}
The remaining numerator factors also depend only on $\bp, \bp'$, and $m$. To display the angular structure directly in coordinate space, define $\bm{e}_0 = 1$ and $\bm{e}_j = (\cos j\phi_R, \sin j\phi_R)$ for $j = 1, 2$, and introduce the target dipole transforms
\begin{equation}
  I_j = \int\frac{\dd^2\bb}{(2\pi)^2}\frac{\dd^2\bR}{2\pi}\,
  e^{-i\bD\cdot\bb - i\bP\cdot\bR}\,K_j(WR)\,T_i(\bR,\bb)\,\bm{e}_j\,,
  \label{eq:Ij_def}
\end{equation}
evaluated with the fundamental or adjoint dipole amplitude as appropriate. Applying Eqs.~\eqref{eq:master_theorem} and~\eqref{eq:spin2_ft} then casts the Jacobian-weighted densities into the compact form
\begin{equation}
  \widehat{F}_q = \frac{N_c u}{2\pi^2}\left(W^2\|I_1\|^2 + m^2|I_0|^2\right),
  \qquad
  \widehat{F}_g = \frac{(N_c^2 - 1)W^4}{2\pi^2}\|I_2\|^2\,,
  \label{eq:Fhat_coord}
\end{equation}
where $W^2 = m^2 + u$ and all explicit dependence on $\bD$ resides inside the target transform $I_j$.

Whenever the target dipole (defined with respect to the midpoint $\bb$, for a spin-zero target or a spin-independent diagonal transition amplitude) has no intrinsic angular correlation between $\bR$ and $\bb$, namely $T(\bR,\bb) = T(R^2, b^2)$ (allowing arbitrary non-factorized radial correlations between $R$ and $b$), the momentum-space correlator $\mathcal{D}(\bq,\xP,\bD)$ depends only on $q^2$ and $\Delta^2$. Rotating the integration variables then eliminates the direction of $\bP$ completely, yielding a model-independent null test:
\begin{equation}
  \widehat{v}_n(\xP, P, \Delta, u) \equiv \frac{\int_0^{2\pi}\dd\theta\,\cos(n\theta)\,\widehat{F}_i}{\int_0^{2\pi}\dd\theta\,\widehat{F}_i} \equiv 0 \qquad (\forall\, n \ge 1)\,,
  \label{eq:null_test}
\end{equation}
evaluated at fixed $\xP, P, \Delta, u$ with $\theta = \phi_P - \phi_\Delta$ and $x = u/(L+u)$ adjusted along the azimuth. Notice that shifting only to the spectator momentum $\bk + \bD_{\mathrm{SW}}$ at fixed $x$ (as discussed in the conclusions of Ref.~\cite{Bhattacharya:2025}) still leaves $|\bP|$ dependent on the azimuth; holding both $P$ and $u$ fixed with the Jacobian weight $1-x$ is necessary to remove all kernel recoil dependence. Here we assume full angular coverage in the domain $L > 0$, $u > 0$, with $P\Delta \neq 0$ and a nonzero angle-integrated density. Defining the radial reference amplitude $T_0(R, b)$ as the average of the full dipole amplitude over the relative angle $\psi = \phi_R - \phi_b$, a nonzero transformed harmonic $\widehat{v}_n$ excludes the radial approximation $T = T_0(R, b)$ within these assumptions. Note that global rotational symmetry of a finite target about the beam axis still permits edge-induced correlations between $\bR$ and $\bb$, which belong to the angular correlations tested by Eq.~\eqref{eq:null_test}. If target spin dependence is retained for a general nucleon, the null hypothesis must hold separately for each helicity transition amplitude contributing to $\frac{1}{2}\sum_{\lambda,\lambda'}\|I_{j,\lambda'\lambda}\|^2$.

\subsection{Small-recoil expansion of the kinematic background in fixed-\texorpdfstring{$(K, x)$}{(K, x)} bins}

Under the same radial-dipole assumption $T(\bR,\bb) = T(R^2, b^2)$, the leading kinematic $v_2$ in standard fixed-$(K, x)$ bins can be predicted analytically from the forward \emph{differential} spectrum at $\bD = 0$, evaluated over a neighbourhood in both longitudinal fraction and transverse momentum. Assume a finite target, a nonzero forward density, and sufficient regularity for a Taylor expansion through fourth order in the recoil components. Setting $U \equiv P^2$, $V \equiv |\bK - \bD|^2$, and $y \equiv u/(u + U + m^2)$ with $u = x(V + m^2)/(1-x)$, we define
\begin{equation}
  \Phi(U, V) \equiv \frac{1 - y}{1 - x}\, F_i\!\left(y, \sqrt{U}, \bD = 0\right), \qquad
  \mathcal{L} \equiv \partial_U + 2\partial_V\,.
\end{equation}
We may then expand $F_i = \Phi(U,V) + \Delta^2\Psi(U,V) + \mathcal{O}(\Delta^4)$, where $\Delta^2\Psi(U,V)$ accounts for the explicit radial recoil dependence of the target. At order $\Delta^2$, this radial term carries no azimuthal dependence. Writing $\phi = \phi_K - \phi_\Delta$, so that $U = K^2 - K\Delta\cos\phi + \Delta^2/4$ and $V = K^2 - 2K\Delta\cos\phi + \Delta^2$, only $\frac{1}{2}K^2\Delta^2\cos^2\phi\,\mathcal{L}^2\Phi$ contributes to the second harmonic at $\mathcal{O}(\Delta^2)$. Using $\langle\cos(2\phi)\cos^2\phi\rangle = 1/4$, we obtain, at $U = V = K^2$,
\begin{equation}
  v_2(K, x; \Delta) = \frac{1}{8}\, K^2 \Delta^2\,\frac{\mathcal{L}^2 \Phi}{\Phi} + \mathcal{O}(\Delta^4)\,.
  \label{eq:small_recoil_v2}
\end{equation}
Because both the kinematic background~\eqref{eq:small_recoil_v2} and the contribution linear in a smooth intrinsic elliptic dipole term can scale as $\mathcal{O}(\Delta^2)$ at small recoil, fixed-$(K,x)$ binning mixes the two effects already at leading order. By contrast, the $(\bP, u)$ transformation~\eqref{eq:null_test} removes the kinematic background to all orders in $\Delta$.

\subsection{Domain of validity and harmonic interference}

Both the linear-polarization identity~\eqref{eq:h1perp_zero} and the $(\bP, u)$ null test~\eqref{eq:null_test} hold for coherent tree-level DTMDs at fixed $\xP$ and $s^+ > 0$. Applying Eq.~\eqref{eq:null_test} to experimental cross sections (such as diffractive SIDIS or $(2+1)$-jet production with Roman Pots at the EIC) additionally requires accounting for the process-dependent hard factor, phase-space constraints, Sudakov radiation, and detector acceptance.

Moreover, a nonzero value of $\widehat{v}_2$ rejects the radial-dipole null hypothesis $T = T(R^2, b^2)$ without uniquely inverting a single elliptic matrix element. In a circular polarization basis, one may factor the spin phase out of each amplitude and expand the remaining azimuthal dependence as $\sum_\ell A_\ell e^{i\ell\theta}$. The second cosine moment of its squared modulus is proportional to $\mathrm{Re}\sum_\ell A_{\ell+2} A_\ell^*$. Higher harmonics such as $\ell = 4$ and $\ell = 6$ can therefore interfere to generate a nonzero $\widehat{v}_2$ even when the target dipole contains no intrinsic $\cos(2\psi)$ term. The direct elliptic interpretation holds to linear order in a small anisotropy around a radial profile, or within a restricted elliptic dipole parametrization such as the one examined below.

\section{Numerical analysis}
\label{sec:numerics}

To illustrate the analytic results of Sections~\ref{sec:equivalence}--\ref{sec:azimuthal} and quantify the interplay between quark mass, kinematic recoil, and intrinsic dipole anisotropy, we perform numerical evaluations in the standard GBW~\cite{Golec-Biernat:1999qor} and MV~\cite{McLerran:1993ni,McLerran:1993ka} dipole models, together with an idealized non-factorized elliptic dipole parametrization. All algebraic identities derived above (including the Dirac trace, thin-shockwave gluon jump, trace--traceless reduction, Bessel recurrence $K_0'' - K_0'/z = K_2$, tensor contraction, symmetric-traceless vanishing~\eqref{eq:linear_pol_theorem}, four-term subtraction of the linear-polarization projection in Eq.~(39) of Ref.~\cite{Hatta:2024xy}, and $(\bP, u)$ Jacobian cancellation~\eqref{eq:delta_free_kernels}) have also been verified symbolically. Throughout this section we set $Q_s = 1\,\mathrm{GeV}$ and $N_c = 3$. For the MV model we take $S_{\mathrm{MV}}(R) = \exp[-Q_A^2 R^2 \ln(e + 1/(\Lambda R))/4]$ with $\Lambda = 0.24\,\mathrm{GeV}$ and $Q_A = Q_s/\sqrt{\ln(e + Q_s/(2\Lambda))} = 0.7984\,\mathrm{GeV}$, using the same input scale for the fundamental and adjoint representations in the comparisons below. The forward and factorized GBW recoil integrals are evaluated by separating the analytic black-disk ($T=1$) piece from the rapidly decaying $S(R)$ term. Further details on the MV complex-contour transform and numerical consistency checks are given in Appendix~\ref{app:benchmarks}.

\subsection{Forward equivalence, heavy-quark mass dependence, and saturation models}

\begin{figure}[t]
  \centering
  \includegraphics[width=\textwidth]{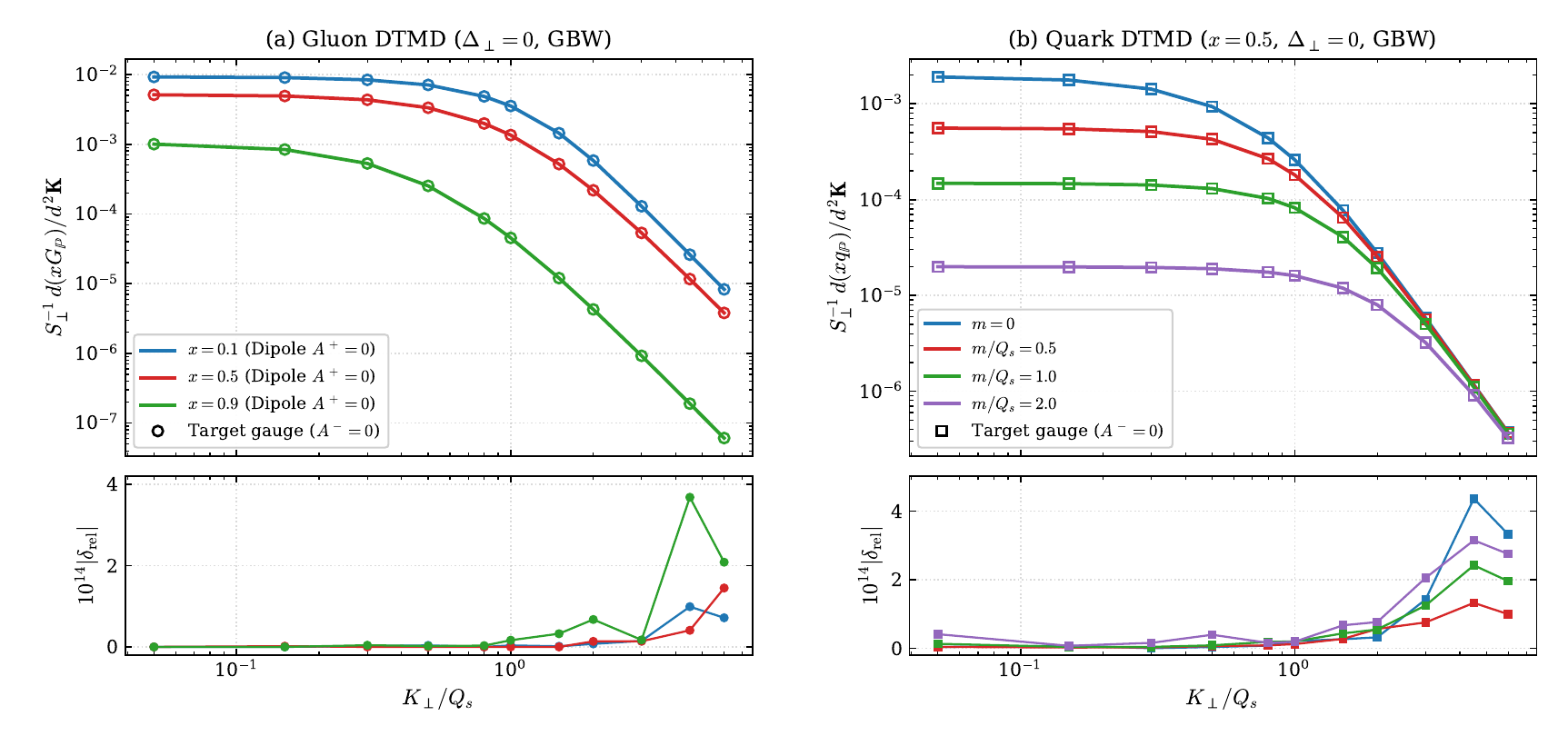}
  \caption{Verification of gauge equivalence at $\bD_\perp = 0$ in the GBW model ($Q_s = 1\,\mathrm{GeV}$): (a) dimensionless gluon DTMD for $x = 0.1, 0.5, 0.9$, and (b) massless and massive quark DTMDs at $x = 0.5$ for $m/Q_s = 0, 0.5, 1.0, 2.0$. Solid lines show the $A^+=0$ dipole Bessel integrals and open markers show the $A^-=0$ target-gauge momentum integrals; lower panels display $10^{14}|\delta_{\mathrm{rel}}|$.}
  \label{fig:equiv}
\end{figure}

\begin{figure}[t]
  \centering
  \includegraphics[width=\textwidth]{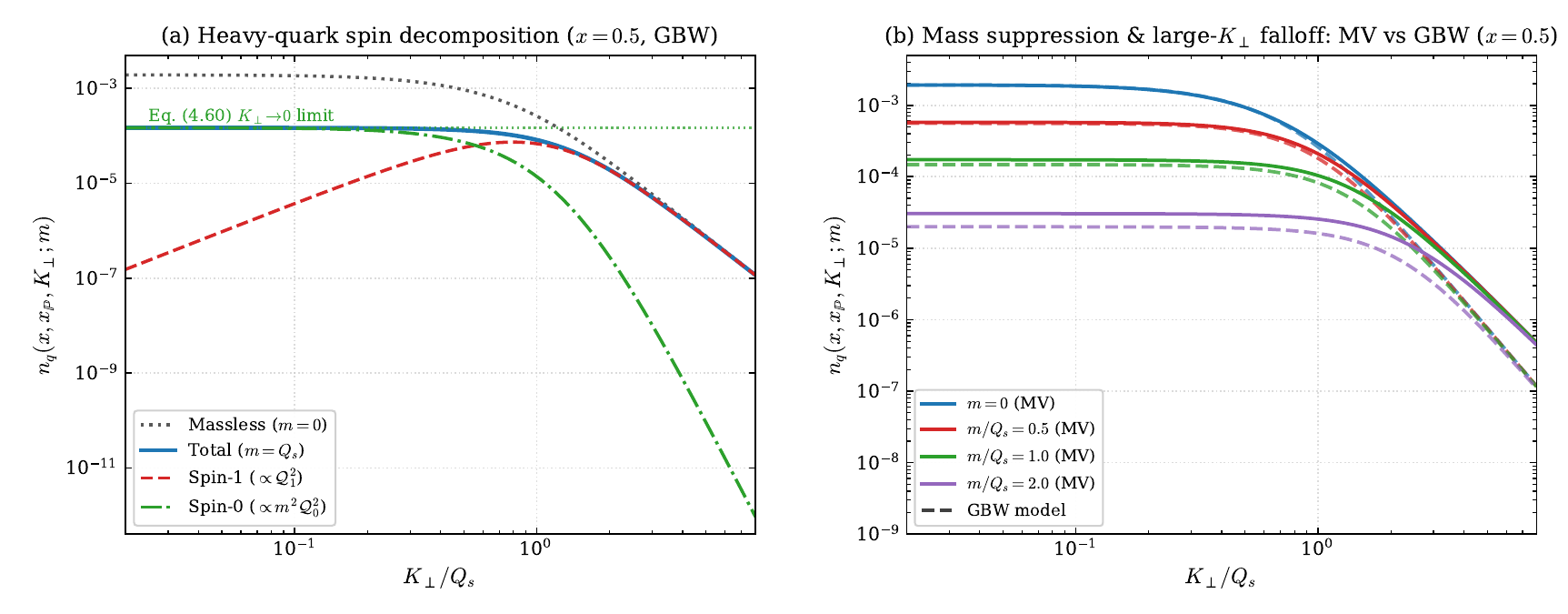}
  \caption{(a) Spin-1 ($\propto \mathcal{Q}_1^2$) and spin-0 ($\propto m^2\mathcal{Q}_0^2$) decomposition of the heavy-quark DTMD at $m = Q_s$ and $x = 0.5$ in the GBW model, compared with the massless case ($m=0$) and the analytic $K_\perp \to 0$ limit of Ref.~\cite{Caucal:2026} Eq.~(4.60). (b) Comparison between the MV (solid) and GBW (dashed) models for $m/Q_s = 0, 0.5, 1.0, 2.0$.}
  \label{fig:heavy}
\end{figure}

Figure~\ref{fig:equiv} compares the $A^+=0$ coordinate-space dipole expressions against the $A^-=0$ momentum-space integrals at $\bD_\perp = 0$ in the GBW model for gluons and for massless and massive quarks. Across all forward equivalence checks summarized in Appendix~\ref{app:benchmarks}, the pairwise relative differences remain $\le 1.99\times10^{-12}$ in the GBW model and $\le 1.49\times 10^{-14}$ in the MV model (via complex-contour Hankel transforms with unitarity error $3.33\times10^{-16}$), confirming the analytic equivalence numerically.

Figure~\ref{fig:heavy} illustrates the role of the heavy-quark mass and the dipole model at $\bD_\perp = 0$. In panel~(a), the massive quark DTMD at $m = Q_s$ and $x = 0.5$ shows a crossover between the spin-0 contribution ($\propto m^2 \mathcal{Q}_0^2$), which approaches the analytic $K_\perp \to 0$ plateau of Eq.~(4.60) in Ref.~\cite{Caucal:2026} and dominates for $K_\perp \lesssim 0.6\,Q_s$, and the spin-1 contribution ($\propto \mathcal{Q}_1^2$), which dominates at larger transverse momenta. Panel~(b) contrasts the MV and GBW models for $m/Q_s = 0, 0.5, 1.0, 2.0$. Increasing the quark mass strongly suppresses the low-$K_\perp$ saturation plateau in both models. At large $K_\perp \gg Q_s, m$, the GBW quark DTMD falls off as a $K_\perp^{-4}$ power law (distinct from the Gaussian momentum distribution of the GBW dipole itself, cf.\ Eq.~(C.23) of Ref.~\cite{Caucal:2026}), while the MV model displays the expected logarithmic enhancement above this $K_\perp^{-4}$ tail.

\subsection{Kinematic azimuthal anisotropies at finite momentum transfer}

\begin{figure}[t]
  \centering
  \includegraphics[width=\textwidth]{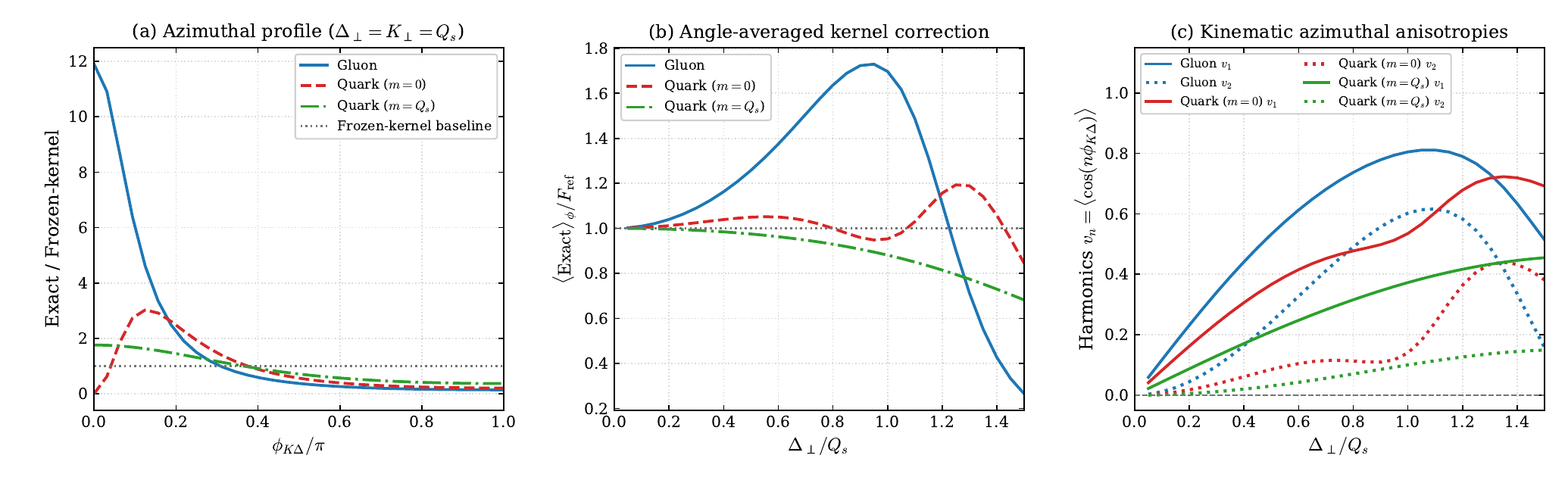}
  \caption{Kinematic $\bD_\perp \neq 0$ kernel effects in fixed-$(K,x)$ bins ($K_\perp = Q_s$, $x = 0.5$, idealized factorized GBW test profile with $B_D = 4.0\,\mathrm{GeV}^{-2}$): (a) azimuthal ratio $\mathrm{Exact}/F_{\mathrm{ref}}$ vs.\ $\phi_{K\Delta}/\pi$ at $\Delta_\perp = Q_s$ (with the $s^+ \to 0^+$ collinear gluon limit reaching $11.897$ as $\phi_{K\Delta} \to 0$); (b) angle-averaged ratio vs.\ $\Delta_\perp/Q_s$; (c) kinematic harmonics $v_1$ (solid) and $v_2$ (dotted) vs.\ $\Delta_\perp/Q_s$.}
  \label{fig:delta}
\end{figure}

To quantify purely kinematic recoil effects in standard fixed-$(K, x)$ bins, we use an idealized factorized GBW test profile, $T(\bR,\bb) = (1 - e^{-Q_s^2 R^2/4})e^{-b^2/(2B_D)}$ with $B_D = 4.0\,\mathrm{GeV}^{-2}$, and compare the full finite-recoil DTMD against the frozen-kernel baseline $F_{\mathrm{ref}} = F|_{\bD=0}\,e^{-B_D\Delta_\perp^2}$ (which keeps $\bD_\perp$ only in the dipole correlator, giving a ratio of unity and $v_1 = v_2 = 0$). This profile (like Eq.~\eqref{eq:elliptic_model} below) serves as a controlled test function for illustrating the analytic formulas and binning prescriptions rather than a microscopic nuclear geometry; if extrapolated to arbitrarily large dipole sizes, a midpoint Gaussian envelope violates the triangle inequality satisfied by $d(\bx,\bm{y}) = \sqrt{1 - \mathrm{Re}\,S(\bx,\bm{y})}$ in a positive-weight Wilson-line ensemble. The resulting azimuthal profiles, angle-averaged ratios, and Fourier harmonics $v_n = \langle\cos(n\phi_{K\Delta})\rangle$ at $K_\perp = Q_s$ and $x = 0.5$ are displayed in Fig.~\ref{fig:delta}. Reversing $\bD \to -\bD$ flips the sign of $v_1$ while leaving $v_2$ unchanged.

The three parton channels behave differently near the collinear configuration. Taking the thin-shockwave limit first and approaching $K_\perp = \Delta_\perp = Q_s$, $\phi_{K\Delta} \to 0$ from $s^+ > 0$, the gluon DTMD reaches the continuous limit $11.897\,F_{\mathrm{ref}}$, where the dipole integral simplifies analytically to $\mathcal{G} = (1 - e^{-z})/z$ with $z = P^2/Q_s^2 = 1/4$. Because the $W \to 0$ limit loses exponential damping at large $R$, roughly $65\%$ of this collinear amplitude comes from $R > 4/Q_s$, making the peak height sensitive to the large-$R$ behaviour of the dipole model. (At finite shockwave width $L^+$, the propagation phase $\bp^2 L^+/(2s^+)$ need not stay small as $s^+ \to 0$, so the two limits cannot be interchanged without further analysis.) In contrast, the massless quark DTMD vanishes smoothly in the $s^+ \to 0^+$ limit because $\omega \to 0$, while a finite heavy-quark mass ($m = Q_s$) keeps $\omega > 0$ and regulates the collinear point. Even at moderate recoil $\Delta_\perp = 0.50\,Q_s$, the angle-averaged ratio reaches $1.2580$ (gluon), $1.0496$ (massless quark), and $0.9749$ (heavy quark $m=Q_s$), while the kinematic harmonics are already sizable: $v_1 = 0.5326, 0.3662, 0.2103$ and $v_2 = 0.2428, 0.0849, 0.0302$, respectively. At $\Delta_\perp = 1.00\,Q_s$, the gluon angle-averaged ratio grows to $1.6972$ with $v_1 = 0.8051$ and $v_2 = 0.6022$, whereas the massless and heavy quark channels give ratios $0.9531$ and $0.8810$, $v_1 = 0.5349$ and $0.3726$, and $v_2 = 0.1397$ and $0.0998$.

\subsection{Kinematic cancellation in \texorpdfstring{$(\bP, u)$}{(P, u)} variables and intrinsic dipole anisotropy}

\begin{figure}[t]
  \centering
  \includegraphics[width=\textwidth]{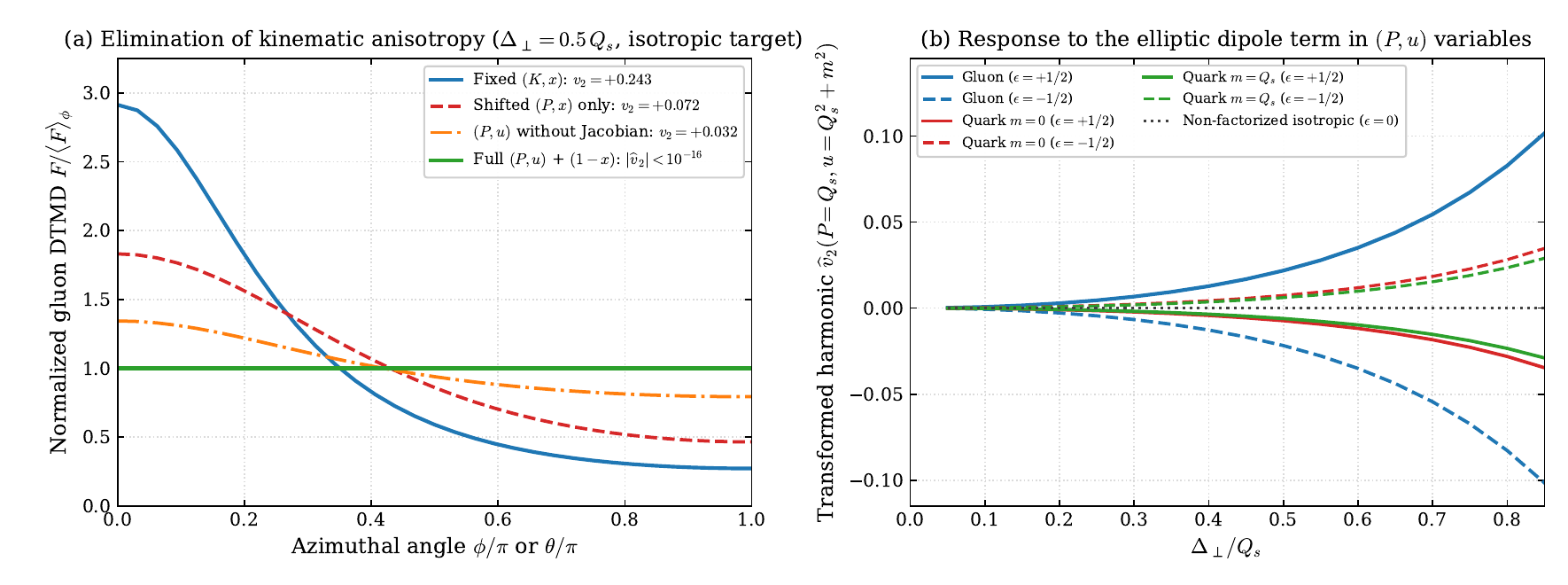}
  \caption{(a) Normalized gluon DTMD azimuthal distribution at $\Delta_\perp = 0.5\,Q_s$ in the isotropic GBW target under four binning prescriptions: only the complete $(\bP, u)$ transformation with the Jacobian weight $1-x$ removes the kinematic modulation completely. (b) Transformed harmonic $\widehat{v}_2(P=Q_s, u=Q_s^2+m^2)$ vs.\ $\Delta_\perp/Q_s$ for the non-factorized elliptic dipole~\eqref{eq:elliptic_model} ($c=1/2$, $\epsilon = \pm 1/2, 0$), illustrating the response to the elliptic term in this model for $0.05 \le \Delta_\perp/Q_s \le 0.85$.}
  \label{fig:pu_elliptic}
\end{figure}

Figure~\ref{fig:pu_elliptic} demonstrates the exact kinematic cancellation of Section~\ref{sec:azimuthal}. In the isotropic GBW target at $\Delta_\perp = 0.5\,Q_s$ ($B_D = 4.0\,\mathrm{GeV}^{-2}$), fixed-$(K,x)$ binning ($K = Q_s, x = 1/2$) produces $v_2 = 0.242754$ (gluon), $0.084901$ (massless quark), and $0.030209$ (heavy quark $m=Q_s$). As shown for the gluon in Fig.~\ref{fig:pu_elliptic}(a), partial transformations still leave substantial residual modulations across all channels. Shifting to fixed $(P = Q_s, x = 1/2)$ gives $v_2 = 0.071998$ (gluon), $-0.013086$ (massless quark), and $-0.000718$ (heavy quark), while fixing $(P = Q_s, u = Q_s^2 + m^2)$ without the Jacobian weight $1-x$ leaves $v_2 = 0.032258$ (gluon and massless quark, equal to the exact rational value $1/31$ from the factor $1/(1-x) = 1 + 16/(17 - 8\cos\theta)$) and $0.007568$ (heavy quark). Only the complete $(\bP, u)$ transformation with $\widehat{F}_i = (1-x)F_i$ flattens the azimuthal distribution, driving $|\widehat{v}_2| < 10^{-16}$ across all three channels. (In practice, when events generated under $\dd x/x$ are rebinned directly into $\dd u/u$ according to Eq.~\eqref{eq:pu_jacobian}, the Jacobian factor $1-x$ is already absorbed into the new differential density and should not be applied a second time.) In addition, the small-recoil expansion~\eqref{eq:small_recoil_v2} predicts a gluon slope $v_2/(\Delta/Q_s)^2 = 1.13149$, in agreement with direct azimuthal integration at $\Delta/Q_s = 0.05$ ($1.12973$) and $\Delta/Q_s = 0.025$ ($1.13105$).

Finally, to test the sensitivity to intrinsic angular correlations in an idealized non-factorized test profile, we evaluate the elliptic dipole model
\begin{equation}
  \begin{aligned}
  T_\epsilon(\bR, \bb) &= t\,e^{-\chi} + t(1-t)\,\chi e^{-2\chi}\big[c + \epsilon\cos(2\psi)\big], \\
  t &= 1 - e^{-Q_s^2 R^2/4}, \qquad \chi = \frac{b^2}{2B_D}, \qquad \psi = \phi_R - \phi_b\,,
  \end{aligned}
  \label{eq:elliptic_model}
\end{equation}
with $c = 1/2$ and $\epsilon \in \{0, \pm 1/2\}$. At $\Delta_\perp = 0.5\,Q_s$, we evaluate each amplitude by both a partial-wave Bessel expansion and a direct two-dimensional Fourier integral over $\bR$ (after the impact-parameter transform), and compare the resulting squared densities. Including the GBW reference profile ($c = \epsilon = 0$) gives four dipole inputs, three parton channels, and 64 azimuths (768 comparisons in total), with a maximum relative discrepancy of $6.00\times10^{-15}$; the $\Delta_\perp/Q_s$ scan in Fig.~\ref{fig:pu_elliptic}(b) is then evaluated using the partial-wave expansion. As shown in Fig.~\ref{fig:pu_elliptic}(b), even in this non-factorized geometry the isotropic case ($\epsilon = 0$) gives $|\widehat{v}_2| < 10^{-16}$, whereas $\epsilon = \pm 1/2$ produces a sign-reversible response: at $\Delta_\perp = 0.5\,Q_s$, we obtain $\widehat{v}_2 = \pm0.021784$ for gluons, $\mp0.007330$ for massless quarks, and $\mp0.006067$ for heavy quarks ($m = Q_s$). In this model, the elliptic term couples $J_j$ to $J_{j\pm 2}$ in the radial integrals, and the quark and gluon channels respond with opposite signs to the same elliptic dipole deformation.

\section{Summary and perspectives}
\label{sec:conclusions}

Working within the tree-level, small-$\xP$, single-spectator, coherent colour-singlet CGC setting established in Refs.~\cite{Iancu:2022lcw,Hatta:2022lzj,Hauksson:2024bvv,Bhattacharya:2025,Caucal:2026}, we have proven the analytic equivalence between target-gauge ($A^- = 0$) operatorial definitions and projectile-gauge ($A^+ = 0$) colour-dipole LCPT formulations of quark and gluon diffractive TMDs. By evaluating the operator matrix elements of Refs.~\cite{Collins:1997sr,Hatta:2022lzj} directly in the pure-gauge target light-cone gauge $A^- = 0$ and adapting the linearized Yang--Mills thin-shockwave boundary matching of Ref.~\cite{Epelbaum:2013waa}, we showed how the transverse gluon discontinuity generates a contact term that vanishes upon coherent colour-singlet averaging at the amplitude level. This derivation reproduces the massive quark and open-index gluon DTMDs at arbitrary momentum transfer $\bD_\perp$ of Refs.~\cite{Caucal:2026,Bhattacharya:2025} under a single set of variables. In the forward limit, building on the matching reports of Refs.~\cite{Bhattacharya:2025,Caucal:2026}, the trace--traceless decomposition and two model-independent pointwise triple-Bessel identities establish the step-by-step analytic correspondence between Ref.~\cite{Hatta:2022lzj} (including its radial Eqs.~(C1)--(C2)) and Refs.~\cite{Iancu:2022lcw,Hauksson:2024bvv}, completing the analytic proof raised in Footnote~3 of Ref.~\cite{Iancu:2022lcw}.

Using the complete finite-recoil splitting kernels, we derived two new structural results for coherent DTMDs at $\bD_\perp \neq 0$ that hold under distinct conditions. The symmetric traceless (linearly polarized) projection of the open-index gluon DTMD tensor vanishes identically before momentum integration, for arbitrary $\bD_\perp \neq 0$, arbitrary intrinsic dipole angular correlations, and every target helicity transition. While the scalar trace $F_g = G^{ii}$ can carry a large $\cos(2\phi_{K\Delta})$ modulation, linear gluon polarization gives no contribution to it at tree level. Under the separate assumption of a radial dipole amplitude $T(\bR,\bb) = T(R^2, b^2)$ (for a spin-zero target or spin-independent diagonal transition amplitude), transforming from fixed $(\bK, x)$ to the variables $(\bP, u)$ weighted by the Jacobian factor $1-x$ removes all explicit recoil dependence from the splitting kernels. Every non-zero azimuthal harmonic $\widehat{v}_n$ ($n \ge 1$) therefore vanishes identically to all orders in $\Delta_\perp$, without requiring radial factorization between $R$ and $b$. This yields a null test for the radial dipole approximation whose second harmonic probes the elliptic component at linear order in small anisotropy, together with an analytic small-recoil prediction for the fixed-$(K,x)$ kinematic background from the forward differential spectrum.

From a phenomenological perspective, these results clarify how azimuthal correlations in coherent diffractive SIDIS and $(2+1)$-jet production at the future EIC~\cite{Accardi:2012qut,AbdulKhalek:2022hcn} (for example with Roman Pots measuring the nuclear recoil $\bD_\perp$) and in diffractive heavy-flavour or dijet photoproduction in UPCs at the LHC~\cite{Klein:2019qfb,CMS:2022lbi,ATLAS:2024mvt,Iancu:2023lel} should be interpreted. Standard fixed-$(K, x)$ binning mixes $\mathcal{O}(\Delta^2)$ kinematic recoil with intrinsic target anisotropies, whereas the $(\bP, u)$ prescription removes the kinematic kernel bias at the DTMD level. Bridging from tree-level DTMDs to physical experimental cross sections will require incorporating process-dependent hard factors, final-state Sudakov resummation~\cite{Mueller:2012uf,Mueller:2013wwa,Iancu:2025dtmd}, and realistic phase-space and detector-acceptance cuts.

Several theoretical extensions remain open for future work. Extending the $A^- = 0$ thin-shockwave calculation to incoherent diffraction~\cite{Rodriguez-Aguilar:2024}, where the nuclear target breaks up and the amplitude-level coherent colour-singlet cancellation established here does not directly apply, requires a cross-section-level analysis specifying the colour projections and allowed final states, as does a dedicated treatment of $s^+ = 0$ zero modes. It will also be interesting to examine how the linear-polarization cancellation and the $(\bP, u)$ kinematic structure are modified beyond tree level once next-to-leading-order corrections and BK/JIMWLK~\cite{Balitsky:1995ub,Kovchegov:1999yj}, DGLAP, and CSS evolutions~\cite{Caucal:2025split,Iancu:2025dtmd} are included.

\acknowledgments

This work is supported in part by the National Natural Science Foundation of China (NSFC) under Grant No.\ 1234710148, and in part by the China Postdoctoral Science Foundation under Grant No.\ 2023M742098.

\appendix

\section{Unit-circle contour derivation of the triple-Bessel identities}
\label{app:contour}

In this appendix, we derive the two pointwise triple-Bessel identities~\eqref{eq:triple_bessel_q} and~\eqref{eq:triple_bessel_g}. Take $k_\perp > 0$, $q_\perp \ge 0$, and $0 < \beta < 1$, and define $A = k_\perp^2 + (1-\beta)q_\perp^2$, $B = 2(1-\beta)k_\perp q_\perp$, and $d = \sqrt{A^2 - B^2} > 0$. Consider the angular integrals
\begin{equation}
  \mathcal{J}_n \equiv \int_0^{2\pi}\frac{\dd\phi}{2\pi}\,\frac{\cos(n\phi)}{A - B\cos\phi}
  \qquad (n = 0, 1, 2, \dots)\,.
\end{equation}
For $B > 0$, evenness of the denominator in $\phi$ allows us to replace $\cos(n\phi)$ by $e^{in\phi}$ under the integral. Setting $z = e^{i\phi}$ and $z_\pm = (A \pm d)/B$, we obtain the unit-circle contour representation
\begin{equation}
  \mathcal{J}_n = -\frac{2}{B}\oint_{|z|=1}\frac{\dd z}{2\pi i}\,
  \frac{z^n}{(z - z_+)(z - z_-)}\,.
\end{equation}
For every integer $n \ge 0$, the integrand is regular at $z = 0$ and encloses only the single pole $z_- = B/(A + d)$ inside $|z| = 1$. Evaluating the residue at $z = z_-$, and noting that for $B = 0$ the original integral directly gives $\delta_{n0}/A$, we arrive at
\begin{equation}
  \mathcal{J}_n = \frac{1}{d}\!\left(\frac{B}{A + d}\right)^n \qquad (n = 0, 1, 2, \dots)\,.
\end{equation}

For a fixed momentum ring $q_\perp$, inserting $T(R) = \int_0^\infty\pi\,\dd q_\perp^2\,\overline{\mathcal{D}}(q_\perp)[1 - J_0(q_\perp R)]$ into the amplitudes before squaring in Eqs.~\eqref{eq:quark_coord_exact} (at $m = 0$) and~\eqref{eq:gluon_coord_exact} maps the left-hand sides of Eqs.~\eqref{eq:triple_bessel_q} and~\eqref{eq:triple_bessel_g} onto the azimuthally averaged momentum-space kernels:
\begin{align}
  \text{LHS of Eq.~\eqref{eq:triple_bessel_q}} &= \sqrt{\frac{\beta}{1-\beta}}\,(1-\beta)\big[1 - k_\perp(k_\perp\mathcal{J}_0 - q_\perp\mathcal{J}_1)\big]\,, \\
  \text{LHS of Eq.~\eqref{eq:triple_bessel_g}} &= (1-\beta)\big[1 - k_\perp^2\mathcal{J}_0 + 2 k_\perp q_\perp\mathcal{J}_1 - q_\perp^2\mathcal{J}_2\big]\,.
\end{align}
For $B > 0$, substituting $\mathcal{J}_0 = 1/d$, $\mathcal{J}_1 = (A/d - 1)/B$, and $\mathcal{J}_2 = (2A^2 - B^2)/(B^2 d) - 2A/B^2$ and simplifying with $d^2 = A^2 - B^2$ yields Eqs.~\eqref{eq:triple_bessel_q} and~\eqref{eq:triple_bessel_g} directly. Let $B_q$ and $B_g$ denote the square brackets on the right-hand sides of Eqs.~\eqref{eq:triple_bessel_q} and~\eqref{eq:triple_bessel_g}, respectively, excluding their prefactors. Convolving with $\pi\dd q_\perp^2\,\overline{\mathcal{D}}_{F,A}(q_\perp)$ and squaring gives $n_q = \frac{N_c x}{32\pi^2(1-x)^2}[\int_0^\infty\dd q^2\overline{\mathcal{D}}_F B_q]^2$ and $n_g = \frac{N_c^2 - 1}{32\pi^2(1-x)^3}[\int_0^\infty\dd q^2\overline{\mathcal{D}}_A B_g]^2$, matching Eqs.~(C1) and~(C2) of Ref.~\cite{Hatta:2022lzj} after the area and recoil conversions.

\section{MV complex-contour transform and numerical consistency checks}
\label{app:benchmarks}

For the MV momentum-space evaluations in Section~\ref{sec:numerics}, the Fourier transform of the dipole $S$-matrix is computed for $q > 0$ along a rotated complex contour (using the branch of the logarithm continuous from the positive real axis),
\begin{equation}
  2\pi D_{\mathrm{MV}}(q) = \mathrm{Re}\int_0^{\infty e^{i\pi/6}}\!\dd r\,r\,H_0^{(1)}(qr)\,S_{\mathrm{MV}}(r)\,,
\end{equation}
which avoids oscillatory cancellations at large $q$ and satisfies the unitarity normalization to $3.33\times10^{-16}$ (at $q = 0$ we use the real-axis integral with $J_0(0) = 1$). Across the four representative points $(x, K_\perp/Q_s) = (0.3, 0.5)$, $(0.5, 1)$, $(0.5, 3)$, and $(0.8, 1.5)$ at $\bD_\perp = 0$, the momentum-space and coordinate-space MV evaluations agree to maximum relative discrepancies of $2.60\times 10^{-15}$ (gluon), $1.10\times 10^{-14}$ (massless quark), and $1.49\times 10^{-14}$ (heavy quark $m = Q_s$).

In the GBW model, all forward and non-forward equivalence identities have been checked to comparable precision. The pointwise triple-Bessel identities~\eqref{eq:triple_bessel_q} and~\eqref{eq:triple_bessel_g} hold to $3.32\times10^{-15}$ and $1.49\times10^{-14}$. Over all 55 combinations of $x \in \{0.1, 0.3, 0.5, 0.7, 0.9\}$ and $K_\perp/Q_s \in [0.05, 6.0]$, the $A^+=0$ dipole integrals match the $A^-=0$ target-gauge integrals to $3.68\times10^{-14}$ (gluon), $1.27\times10^{-13}$ (massless quark), and $3.47\times10^{-13}$ (massive quark, $m/Q_s \in \{0.5, 1, 2, 4\}$), and match Eqs.~(C1)--(C2) of Ref.~\cite{Hatta:2022lzj} to $1.03\times10^{-13}$ (quark) and $1.99\times10^{-12}$ (gluon). At finite recoil ($K_\perp = Q_s$, $x = 0.5$, $\Delta_\perp/Q_s \in \{0.3, 0.8, 1.4\}$, $\phi_{K\Delta} = j\pi/3$), the coordinate- and momentum-space representations agree to $5.30\times10^{-15}$ (quark, $m = 0, Q_s$) and $2.29\times10^{-15}$ (gluon). The angular scans in Section~\ref{sec:numerics} use 64 equally spaced points around the full circle, with the collinear sample at $K = \Delta = Q_s$ assigned its $s^+ \to 0^+$ limit. Finally, for the dimensionless densities $n_f = S_\perp^{-1}\dd(xf_{\mathbb{P}})/\dd^2\bK$ at $x = 0.5$, approaching $K_\perp \to 0$ reproduces the analytic limits in Eqs.~(D.10) and~(4.60) of Ref.~\cite{Caucal:2026}: at $K_\perp = 10^{-4}Q_s$ the gluon density lies within a finite-$K_\perp$ shift of $2.00\times10^{-8}$ of the analytic limit $5.13299\times10^{-3}$, and at $K_\perp = 10^{-5}Q_s$ the heavy-quark ($m = Q_s$) density lies within $4.22\times10^{-11}$ of $1.48059\times10^{-4}$.

\section*{Data and code availability}

The analysis scripts and generated numerical arrays are available from the author upon reasonable request.

\end{document}